\documentclass[11pt]{article}

\usepackage{amsmath,amssymb,amsthm,amscd,mathrsfs,cite}
\usepackage{amsfonts}
\usepackage{physics}
\usepackage{tensor}
\usepackage{slashed}
\usepackage{braket}
\usepackage{mathtools}
\usepackage{dynkin-diagrams}

\usepackage{array}
\usepackage{longtable}
\usepackage{multirow}
\usepackage{booktabs}
\usepackage{siunitx}
\usepackage{colortbl}
\usepackage{csvsimple}
\usepackage{bigdelim}

\usepackage{graphicx}
\usepackage[export]{adjustbox}
\usepackage{wrapfig}
\usepackage{float}

\usepackage{subcaption}
\usepackage{youngtab}
\usepackage{rotating}

\usepackage{color}
\usepackage{ulem}  
\usepackage{comment}
\usepackage{titlesec}
\usepackage{titling}
\usepackage{fancyhdr}

\usepackage[colorlinks=true, linkcolor=blue, citecolor=blue, urlcolor=cyan]{hyperref}

\numberwithin{equation}{section}

\renewcommand{\emph}[1]{\textit{#1}}

\pdfoutput=1 
\usepackage{tikz}
\usetikzlibrary{shapes.geometric,through,decorations.pathmorphing,decorations.markings,arrows.meta,quotes,mindmap,shapes.symbols,shapes.arrows,automata,angles,3d,trees,shadows,automata,arrows,
shapes.callouts}

\theoremstyle{definition}

\newcommand{\Blue}[1]{\textcolor{blue}{#1}}

\definecolor{DeepBlue}{RGB}{54,54,182}
\definecolor{WarmOrange}{RGB}{234,126,37}
\definecolor{SoftGreen}{RGB}{45,139,82}
\definecolor{SoftGray}{RGB}{240,241,248}
\definecolor{DarkText}{RGB}{28,30,42}

\usepackage{cancel}   
\usepackage{comment}   

\def \be {\begin{equation}}
\def \ee {\end{equation}}
\def \ba {\begin{aligned}}
\def \ea {\end{aligned}}

\newcommand{\re}{{\rm e}}
\newcommand{\ri}{{\rm i}}
\newcommand{\rd}{{\rm d}}

\def\mb{\mathbb}
\def\mc{\mathcal}

\begin{document}
\begin{titlepage}
\begin{flushright}
USTC-ICTS/PCFT-26-101\\
TIT/HEP-716\\
December, 2026
\end{flushright}
\vspace{0.5cm}
\begin{center}
{\Large \bf  
ODE/IM correspondence for $SU(2)_k\times SU(2)_l/SU(2)_{k+l}$\,: Integrals of motion, WKB and Suzuki equations}
\lineskip .75em
\vskip 2.5cm
{Katsushi Ito$^{a,}$\footnote{ito@phys.sci.isct.ac.jp}
, Hongfei Shu$^{b,}$\footnote{ shuphy124@gmail.com, shu@zzu.edu.cn
} and Jingjing Yang$^{c,d,}$\footnote{jj150632@mail.ustc.edu.cn, jjyang@ustc.edu.cn}
}
\vskip 2.5em
 {\normalsize\it 
 $^{a}$ Department of Physics, Institute of Science Tokyo,
Tokyo, 152-8551, Japan\\
$^{b}$Institute for Astrophysics,
Zhengzhou University, Zhengzhou, Henan 450001, China\\

$^{c}$Interdisciplinary Center for Theoretical Study,
University of Science and Technology of China, Hefei, Anhui 230026, China\\
$^{d}$Peng Huanwu Center for Fundamental Theory, Hefei, Anhui 230026, China
}
\vskip 3.0em
\end{center}

\begin{abstract}
We study the quantum integrability structure of the coset CFT $SU(2)_k\times SU(2)_l/SU(2)_{k+l}$ by the ODE/IM correspondence. We use the free-field realization of the coset CFT obtained by decomposing the theory into a $\mathbb{Z}_k$ parafermion and a free boson coupled with a background charge. The integrals of motion are constructed by the commutation relations with the screening charges and the integrable perturbation operators. We then study the WKB expansion of the Schr\"odinger equation with a monomial potential raised to the $k$-th power and a centrifugal term. We show that the period integrals over the Pochhammer contour agree with the integrals of motion. Based on the Stokes data, we construct the $Y$-system associated with the ODE; for $k>1$ it does not take a closed form. By incorporating the $Q$-functions and the $T$-functions and studying their boundary conditions, we obtain a closed system. We derive the non-linear integral equations called the Suzuki equations or the hybrid non-linear integral equations (NLIEs). We numerically test the Suzuki equations derived from the ODE against the WKB expansions and find good agreement. Analytic continuation of the Suzuki equations with respect to the angular momentum is also explored.  

\end{abstract}

\end{titlepage}

\tableofcontents
\newpage

\section{Introduction}

In two-dimensional integrable quantum field theories, there exists an infinite family of mutually commuting local integrals of motion. A typical integrable field theory is realized as a perturbation of conformal field theory (CFT) \cite{Zamolodchikov:1989hfa}. In conformal field theory,  the integrals of motion can be constructed from conserved currents in the chiral algebra \cite{Sasaki:1987mm, Eguchi:1989hs, Kupershmidt:1989bf}. A free-field realization allows us to identify currents through their commutation with screening charges and integrable perturbation operators \cite{Feigin:1993sb}. In \cite{Bazhanov:1994ft}, the transfer matrices and the Baxter Q-operator are constructed from the free field. They become the generating functions of local and non-local conserved charges. 

The ODE/IM correspondence offers a remarkable way to compute the eigenvalues of integrals of motion. It relates the spectral and Stokes data of an ordinary differential equation to transfer matrices and the Baxter $Q$-functions of a quantum integrable model \cite{Bazhanov:1994ft, Bazhanov:1996dr, Bazhanov:1998wj, Dorey:1998pt, Dorey:2007zx, Dorey:2019ngq}. The key point for our purposes is that the transfer matrices contain the local integrals of motion in their asymptotic expansions. The same differential equation can therefore be used both to compute these charge eigenvalues order by order through the WKB analysis and to describe the $T$- and $Q$-functions non-perturbatively. This interplay between integrability and spectral geometry also underlies extensions to higher-rank and massive integrable models \cite{Dorey:2006an, Masoero:2023vka, Lukyanov:2010rn}, as well as applications to quantum mechanics \cite{Iwaki:2014vad, Ito:2018eon,Ito:2019jio,Ito:2023cyz, Ito:2024nlt, Shu:2025mwe,Ito:2025pfo}, supersymmetric gauge theories \cite{Ito:2017ypt, Fioravanti:2019vxi, Fioravanti:2022bqf, Ito:2024wxw, Fioravanti:2026ouc} and related problems in conformal field theory \cite{Kudrna:2025bzg, Ashok:2026mfy}.

In this paper, we apply this correspondence to the Goddard-Kent-Olive (GKO) coset model $SU(2)_k\times SU(2)_l/SU(2)_{k+l}$ \cite{Goddard:1984vk, Goddard:1986ee}, which admits a realization in terms of $\mb Z_k$ parafermions coupled to a free boson with background charge \cite{DiFrancesco:1988xz}. Parafermionic CFTs were introduced by Fateev and Zamolodchikov \cite{Fateev:1985mm} and subsequently developed through coset constructions and free-field realizations \cite{Gerasimov:1989mz, Ito:1989cm, Ito:1989yy}. The coset theories are also related to fractional supersymmetric sine-Gordon models through their integrable massive perturbations \cite{Bernard:1990ti, Dunning:2002tt, Bajnok:2003dk}. Babenko and Smirnov \cite{Babenko:2017fmu} showed how local integrals of motion of the $k=2$ coset CFT can be extracted from the ultraviolet limit of the non-linear integral equations for the ${\cal N}=1$ supersymmetric sine-Gordon model and compared them with the WKB results. 
Their analysis already draws on the more general ODE studied by Lukyanov \cite{Lukyanov:2006gv} and Dorey et al. \cite{Dorey:2006an}. These integral equations originate in Suzuki's work on higher-spin chains and in subsequent studies of ordinary and fractional supersymmetric sine-Gordon models \cite{Suzuki:1998ve, Dunning:2002tt, Bajnok:2003dk, Hegedus:2006st}. In this paper, we refer to them as the Suzuki equations or hybrid non-linear integral equations (NLIEs)\footnote{See also \cite{Suzuki:2011dj} for a review.}. In contrast to starting from a massive theory and taking its ultraviolet limit, we focus on the conformal theories themselves and start directly from the ODE and derive a finite system of integral equations from its Stokes data in general $k$. This extends the $k=2$ comparison in \cite{Babenko:2017fmu} to the whole coset family and allows us to independently check the eigenvalues of the local integrals of motion.

The three descriptions play different roles. The chiral algebra provides a baseline by giving low-spin charge eigenvalues on the highest-weight states. The WKB periods reproduce these low-spin eigenvalues and provide a recurrence relation for higher spin. The Suzuki equations determine the $T$-function, whose large-rapidity asymptotic expansion encodes the same local integrals of motion. They also give the effective central charge, providing a separate check against the CFT. The agreement persists in the analytically continued sectors, where the source-free Suzuki equations must be modified. The relation between conserved charges and the WKB periods in other CFTs can be found in  \cite{Bazhanov:2001xm,Ashok:2024ygp,Ashok:2024zmw,Ito:2024kza,Kudrna:2025bzg, Ide:2026cxp}.

The agreement of the asymptotic coefficients also raises a question that cannot be settled order by order. Does the Borel resummation of the WKB periods recover the $T$-function itself? The large-order behavior allows us to address this question by relating the singularities of the Borel transform to the adjacent classical WKB period \cite{Grassi:2021wpw, Ito:2024wxw, Hao:2025azt}. At the $k=1$ free-fermion point, we establish the relation explicitly. Away from this point, we propose a relation between the WKB period and the function $T_k$ based on the Borel–Pad{\'e} comparisons, while a proof remains an open problem. A complementary exact treatment of the ODE/IM correspondence at the quantum KdV free-fermion point is given in \cite{Masoero:2026rvz}.

Our results thus connect three complementary descriptions of the same quantum integrability structure: the conserved charges constructed from the chiral algebra, the quantum periods obtained from the WKB recursion, and the $T$-function determined by the Suzuki equations. Their agreement provides a nontrivial test of the ODE/IM correspondence for the coset CFT and clarifies how functional relations, conserved charges, and the WKB geometry emerge from a common spectral problem. 

This paper is organized as follows. Section \ref{sec:coset-CFT} reviews the coset CFT and constructs the first few local integrals of motion from the free-field realization. Section \ref{sec:wkb} develops the WKB recursion and studies the large-order behavior of the quantum periods. Section \ref{sec:functional-relations} obtains the functional relations from the Stokes data of the ODE, and Section \ref{sec:suzuki} derives the Suzuki equations, extracts the ultraviolet observables, and studies their analytic continuation. Section \ref{sec:conclusion} concludes with open questions and a discussion of possible extensions.

\section{Parafermionic Coset CFT and Integrals of Motion}
\label{sec:coset-CFT}

In this section, we review the integrals of motion of the coset CFT $SU(2)_k\times SU(2)_l/SU(2)_{k+l}$ \cite{Goddard:1986ee}. This gives a direct CFT calculation, against which we can compare the results from WKB and NLIEs in the next sections.
It is convenient to realize the coset CFT as a product of the $\mathbb{Z}_k$ parafermion theory and a free boson coupled with the background charge \cite{DiFrancesco:1988xz}. 
The energy-momentum tensor on the complex plane with coordinate $z$ is defined by
\begin{align}\label{eq:gkoemt}
    T(z)&=T_{\mathbb{Z}_k}-\frac{1}{2}(\partial \Phi)^2-{Q\over \sqrt{2k}}\partial^2\Phi. 
\end{align}
Here $T_{\mathbb{Z}_k}$ denotes the energy-momentum tensor of $\mathbb{Z}_k$-parafermion \cite{Fateev:1985mm,Gepner:1986hr} with central charge $c_k={2(k-1)\over k+2}$. 
$\Phi(z)$ denotes a free boson with the OPE
\begin{align}
    \Phi(z)\Phi(w)&=-\log(z-w)+\cdots
\end{align}
The background charge $Q$ for a free boson $\Phi$ is parametrized by a parameter $\beta$ as
\begin{align}\label{eq:Q-beta-relation}
    Q=-\ri\left(\beta-{1\over \beta}\right).
\end{align}
The total central charge of \eqref{eq:gkoemt} is
\begin{align}
    c&=2-{6\over k+2}+1+{6Q^2\over k}.
\end{align}
For $Q=\ri\frac{k}{\sqrt{(k+l+2)(l+2)}}$, we recover the central charge of the coset model.
When we apply the free field realization for the $\mathbb{Z}_k$-parafermions
\cite{Gerasimov:1989mz,Ito:1989yy,Nemeschansky:1989wg}, the $T_{\mathbb{Z}_k}$ is represented by two free bosons
$(\varphi_1,\varphi_2)$ with the OPEs $\varphi_i(z)\varphi_j(w)=-\delta_{ij}\log(z-w)+\cdots$ as
\begin{align}
    T_{\mathbb{Z}_k}=-{1\over2}(\partial\varphi_1)^2-{1\over2}(\partial\varphi_2)^2-{\ri\over \sqrt{2}\alpha_+} \partial^2\varphi_1,
\end{align}
where $\alpha_+=\sqrt{k+2}$.

The chiral algebra of $\mathbb{Z}_k$ parafermion theory  is characterized by the fractional spin currents, and their OPEs induce a set of W-currents 
with integer spins \cite{Bakas:1990sh,Narganes-Quijano:1990mol}.
One can also define the $W$-currents as the commutants of the screening operators. In the case of the parafermionic algebra, we have three screening currents, two of which suffice to obtain the W-currents:
 \begin{align}
 V_{\pm}&=:\exp\left( \ri{\alpha_+ \over\sqrt{2}}\varphi_1\pm \sqrt{k\over2}\varphi_2 \right):\,,
 \end{align}
 where $::$ denotes the normal ordering.

To describe the integrals of motion in the $SU(2)$ coset model, it is convenient to map the model into the Fateev model \cite{Fateev:1996ea}.
Let  $\phi_i(z)$ ($i=1,2,3$) be  free bosons with OPE
\begin{align}
\phi_i(z)\phi_j(w)&=-\delta_{ij}\log(z-w)+\cdots.
\end{align}
Defining $p_i(z)={\rm i} \partial \phi_i(z)$, we have
\begin{align}
p_i(z)p_j(w)&={\delta_{ij}\over (z-w)^2}+\cdots.
\end{align}
The energy-momentum tensor is defined by
\begin{align}
T(z)&=\sum_{i=1}^{3} \left( {1\over2}(p_ip_i)+{1\over 2\sqrt{2}a_i}\partial p_i \right),
\end{align}
where the bracket is the normal ordered product of the operators.
The central charge is given by
\begin{align}
c=3-{3\over2}\sum_{i=1}^{3}{1\over a_i^2}.
\end{align}
This CFT is equivalent to the coset model by field redefinition
\begin{align}
\phi_1&=\varphi_1,\\
\phi_2&={1\over \sqrt{1-\beta^2}} (-\ri\beta \varphi_2+\Phi),\\
\phi_3&={1\over \sqrt{1-\beta^2}} (\varphi_2+\ri\beta\Phi).
\end{align}
with
\begin{align}
    a_1&=-{\alpha_+\over2}, \quad a_2=-{\beta \sqrt{k} \over 2\sqrt{1-\beta^2}}, \quad a_3={\ri\sqrt{k}\over 2\sqrt{1-\beta^2}} .
\end{align}
These parameters $a_i$ satisfy the constraint \cite{Fateev:1996ea}
\begin{align}\label{eq:constraint1}
a_1^2+a_2^2+a_3^2&={1\over2}.
\end{align}

Let us introduce a vertex operator $V_q(z)=:\re^{\ri q \phi(z)}:=: \re^{\ri q_i\phi_i(z)}:$ with charge $q=(q_1,q_2,q_3)$. It satisfies the OPE:
\begin{align}
p_i(z)V_q(w)&={q_i V_q(w) \over z-w}+\cdots.
\end{align}
For the charge $\tilde{q}=(\epsilon_1 \sqrt{2}a_1,  \epsilon_2 \sqrt{2}a_2,\epsilon_3 \sqrt{2}a_3)$ with $\epsilon_i=\pm 1$,
the conformal dimension of $V_{\tilde{q}}$ is given by
\begin{align}
\Delta_{\tilde{q}}
&=\sum_i a_i^2-{1\over2}\sum_i \epsilon_i.
\end{align}
Under the constraint \eqref{eq:constraint1}, it becomes
\begin{align}
\Delta_{\tilde{q}}&={1-\sum_{i=1}^{3}\epsilon_i \over2}.
\end{align}
The screening operator is defined by the condition $\Delta_{\tilde{q}}=1$, which implies
that
\begin{align}
\sum_i \epsilon_i &=-1.
\end{align}
We find  the three solutions
\begin{align}\label{eq:scr1}
(\epsilon_1, \epsilon_2, \epsilon_3)&=(-1,-1,1), (-1,1,-1), (1,-1,-1).
\end{align}
We note that the first two choices provide the screening operators for $\mathbb{Z}_k$ parafermions.
The integrable perturbation operator in the Fateev model is defined by
\begin{align}
\sum_i \epsilon_i &=3,
\end{align}
which corresponds to 
\begin{align}\label{eq:per1}
(\epsilon_1, \epsilon_2, \epsilon_3)&=(1,1,1).
\end{align}
The set of screening operators and the perturbation operators are invariant under two $\mathbb{Z}_2$-transformations:
\begin{align}
(\epsilon_1, \epsilon_2, \epsilon_3)&\rightarrow (-\epsilon_1, -\epsilon_2,  \epsilon_3),
\\
(\epsilon_1, \epsilon_2, \epsilon_3)&\rightarrow (\epsilon_1, - \epsilon_2, - \epsilon_3).
\end{align}
which correspond to the $\mathbb{Z}_2\times \mathbb{Z}_2$ transformation of $p_i$:
\begin{align}
(p_1,p_2,p_3)&\rightarrow (-p_1,-p_2,p_3),\\
(p_1,p_2,p_3)&\rightarrow (p_1,-p_2,-p_3).
\end{align}

We define the conserved currents $J_s(z)$ of spin $s$ such that, for any screening operator and perturbation operator $V_{\tilde{q}}$ labeled by \eqref{eq:scr1} and \eqref{eq:per1}, they satisfy the condition that the first-order pole in the OPE 
$V_{\tilde{q}}(z) J_s(w)$ is a total derivative:
\begin{align}\label{eq:screq}
\mathrm{Res}_{z=w}\left( V_{\tilde{q}}(z) J_s(w)\right)&=\partial_w (F^{\tilde{q}}_s V_a)(w).
\end{align}
Here $F^{\tilde{q}}_s(w)$ is a spin $s-2$ operator.
$J_s(z)$ is expressed as a linear combination of the basis of polynomials of differentials of $p_i$
\begin{align}\label{eq:curr1}
(\partial^{d_{i_1}}p_{i_1}(\partial^{d_{i_2}}p_{i_2}\cdots)),
\end{align}
where $i_k=1,2,3$ and $d_{i_k}\in \mathbb{Z}_{\geq 0}$.
They also satisfy the condition
\begin{align}
\sum_{k}(d_{i_k}+1)=s.
\end{align}
Let $B_{s}$ denote the basis of the spin-$s$ currents. 
The conserved current $J_s$ is expanded in the basis of $B_s$. However, we can remove total derivative terms since these do not contribute 
to the integrals of motion. Moreover, we can choose the  $\mathbb{Z}_2\times \mathbb{Z}_2$-invariant subset $[B_s/\partial B_{s-1}]^{\mathbb{Z}_2\times \mathbb{Z}_2}$ of it  due to the symmetry of $V_a$.
Now we expand the conserved current in the reduced basis as
\begin{align}
J_s&=\sum_{b_i\in [B_s/\partial B_{s-1}]^{\mathbb{Z}_2\times \mathbb{Z}_2}}t_i b_i.
\end{align}
The coefficients $t_i$ are determined by the equations \eqref{eq:screq} up to an overall normalization factor.
For example, for $s=4$ we have $\mathrm{dim}B_4=51$. However, the total derivative terms come from $B_3$, which has $22$ elements. Imposing the $\mathbb{Z}_2\times \mathbb{Z}_2$-invariance leaves 11 elements in $[B_4/\partial B_{3}]^{\mathbb{Z}_2\times \mathbb{Z}_2}$.
The OPE between the vertex operator $V_{\tilde{q}}(z)$ with $\tilde{q}=(\epsilon_1 \sqrt{2}a_1,  \epsilon_2 \sqrt{2}a_2,\epsilon_3 \sqrt{2}a_3)$ and the operator of the form \eqref{eq:curr1} is obtained by using the formula
\begin{align}
V_{\tilde{q}}(z) \partial^{d_i}p_i(w)&=: V_{\tilde{q}}(z) \partial^{d_i}p_i(w):-V_{\tilde{q}}(z) {\epsilon_i \sqrt{2}a_i d_i! \over (z-w)^{d_i+1} }+\cdots,
\end{align}
repeatedly.
Then the OPE with the current \eqref{eq:curr1} turns out to be 
\begin{align}
&: V_{\tilde{q}}(z)  \prod_{k} \left(\partial^{d_{i_k}}p_{i_k}(w)-{\epsilon_{i_k} \sqrt{2}a_{i_k} d_{i_k}! \over (z-w)^{d_{i_k}+1} } \right):.
\end{align}
We then expand $V_{\tilde{q}}(z)$ around $z=w$;
\begin{align}
V_{\tilde{q}}(z)  =\sum_{k=0}{1\over k!} \partial^k V_{\tilde{q}}(w) (z-w)^k.
\end{align}
Here 
\begin{align}
\partial^k V_{\tilde{q}}&=(\hat{B}_k V_{\tilde{q}}).
\end{align}
$\hat{B}_k$ satisfies the recurrence relation $\hat{B}_{k+1}=\partial \hat{B}_k+\hat{Q}\hat{B}_k$ with
$\hat{B}_0=1$ and  $\hat{B}_1=\hat{Q}:=\sum_{i=1}^{3}\tilde{q}_i p_i$. 
Substituting the expansion and extracting the coefficient of the simple pole, we obtain the LHS of 
the equation \eqref{eq:screq}. Then the solution for the parameters $t_i$ is found by solving a set of linear equations.
We find that there exist conserved currents for even $s=2,4,6,\dots$ and no solution for odd $s$.
For example, $J_2(z)$ and $J_4(z)$ are given by
\begin{align}
    J_2(z)&= t \sum_{i=1}^{3} (p_ip_i)(z), \\
    J_4(z)&=t_1 (p_1(p_1(p_1p_1)))+t_2 (p_1(p_1(p_2p_2)))+t_3 (p_1(p_1(p_3p_3))) +t_4 (p_2(p_2 (p_2p_2))))
     \nonumber\\
    & +t_5 (p_2(p_2(p_3p_3)))
    +t_6 (p_3(p_3(p_3p_3))) +t_7 (\partial p_1 (p_2p_3))+t_8 (p_1(\partial p_2 p_3))
     \nonumber\\
    &+t_9 (\partial p_1\partial p_1)+
    t_{10} (\partial p_2\partial p_2)+t_{11} (\partial p_3\partial p_3).
\end{align}
Here
\begin{align}
t_1&= \tau (3x_2-1) (3x_3-1) x_1,
\quad
t_2=\tau 6 (3x_3-1)x_1 x_2,\nonumber \\
t_3&=\tau 6 (3x_2-1) x_1 x_3,\quad 
t_4=\tau (3x_1-1) (3x_3-1) x_2,
\nonumber \\
t_5&= \tau 6(3x_1-1)x_2 x_3,\quad
t_6= \tau (3x_1-1) (3x_2-1) x_3, \nonumber
\\
t_7&=-\tau 12(x_1-x_3)\sqrt{x_1 x_2 x_3},\quad
t_8=-\tau 12(x_2-x_3)\sqrt{x_1 x_2 x_3},\nonumber 
\\
t_9&=\tau d_1,\quad
t_{10}=\tau d_2,\quad
t_{11}=\tau d_3,
\end{align}
and
$d_i=x_i^2-2+9\sigma_2-30\sigma_3$ with $\sigma_2=x_1 x_2+x_1 x_3+x_2 x_3$ and $\sigma_3=x_1 x_2 x_3$. Here we set $x_i=2a_i^2$ and the normalization factor $\tau$ is fixed as 
\begin{align}
    \tau&={5c+22 \over 60(3x_1-1)(3x_2-1)(3x_3-1)}.
\end{align}

By the conformal map from the complex plane to the cylinder $u=\frac{1}{\ri}\log z$, with $u=\sigma-\ri\tau$, we define the conserved current
$\tilde{J}_s(u)$ on the cylinder. 
We then define the conserved charge as the integral over a circle $\sigma\in [0,2\pi]$:
\begin{align}
I_{s-1}&={1\over 2\pi}\int_0^{2\pi} \tilde{J}_s(\sigma)d\sigma.
\end{align}
We next evaluate the eigenvalue of the integral of motion $I_{s-1}$ on the highest-weight state of the Virasoro algebra. By the conformal map, $p_i(z)$ transforms to $\tilde{p}_i(u)=\ri z p(z)-{\ri\over 2\sqrt{2}a_i}$.
Expanding $\tilde{p}_i(u)=\ri \sum_{n\in\mathbb{Z}} \tilde{a}_{i,n}e^{-\ri nu}$,
we define the highest-weight state $|\mu_1,\mu_2,\mu_3\rangle$ by
\begin{align}
    \tilde{a}_{j,0}|\mu_1,\mu_2,\mu_3\rangle= \mu_j |\mu_1,\mu_2,\mu_3\rangle,
    \nonumber\\
    \tilde{a}_{j,n}|\mu_1,\mu_2,\mu_3\rangle=0, \quad (n\geq 1).
\end{align}
We denote by $\langle I_{s-1} \rangle$ the expectation value in the highest-weight state $|\mu_1,\mu_2,\mu_3\rangle$.
We can use the Wick theorem to evaluate the expectation value of the integral of motion 
$I_{s-1}$. 
Note that the one-point function of $\tilde{p}_i$ on the cylinder is given by $\langle \tilde{p}_i\rangle=\ri\mu_i$, which is nonzero because  $p_i$ is not primary with respect to the energy-momentum tensor $T(z)$. We also find $\langle \partial^{d_i} \tilde{p}_i\rangle=0$ for $d_i>0$.
We also calculate the contraction of  two operators $ \partial^{d_i}\tilde{p}_i$ and $\partial^{d_j} \tilde{p}_j$ in the bracket on the cylinder, which takes the form \cite{Dymarsky:2019iny,Ito:2024kza}
\begin{align}
\langle \partial^{d_i}\tilde{p}_i \partial^{d_j} \tilde{p}_j \rangle_{c}=\delta_{ij} c_{d_i+d_j} (-1)^{d_j},
\end{align}
where 
\begin{align}
c_0&={1\over12}, \quad c_2={1\over120}, \quad c_4={1\over252}, \cdots. 
\end{align}
The expectation value of a normal ordered product \eqref{eq:curr1} can be evaluated in terms of the contractions and the 1-point functions. 
For example, one finds
\begin{align}
\langle (\tilde{p}_i \tilde{p}_i)\rangle&=\langle \tilde{p}_i\rangle^2+\langle \tilde{p}_i \tilde{p}_i\rangle_c=-\mu_i^2+{1\over12},\\
\langle \tilde{p}_i^4 \rangle&=\langle \tilde{p}_i\rangle^4+6 \langle \tilde{p}_i \tilde{p}_i\rangle_c \langle \tilde{p}_i\rangle^2+
3\langle \tilde{p}_i \tilde{p}_i\rangle_c^2=\mu_i^4-{1\over2} \mu_i^2+{1\over 48}.
\end{align}
Now the eigenvalues of the first two integrals of motion are \cite{Fateev:1996ea}
\begin{align}
\langle I_1 \rangle&=\sum_{i=1}^{3}{1\over2} \left(-\mu_i^2+{1\over12}\right), \\
\langle I_3\rangle&=t_1 (\mu_1^4-{1\over2} \mu_1^2+{1\over 48})
+t_2 (-\mu_1^2+{1\over12})(-\mu_2^2+{1\over12})
+t_3  (-\mu_1^2+{1\over12})(-\mu_3^2+{1\over12})
+t_4 (\mu_2^4-{1\over2} \mu_2^2+{1\over 48})
\nonumber\\
&+t_5 (-\mu_2^2+{1\over12})(-\mu_3^2+{1\over12})
+t_6 (\mu_3^4-{1\over2} \mu_3^2+{1\over 48})
-(t_9+t_{10}+t_{11}){1\over 120}.
\end{align}
The explicit form of $\langle I_5\rangle$ is omitted.

To find the integrals of motion in the coset model, we set the parameters $\mu_i$ as
\begin{align}
\mu_1&=-{1\over \sqrt{2(k+2)}}, \quad \mu_2={\sqrt{2}\mc P\over \sqrt{1-\beta^2}}, \quad \mu_3={\ri\sqrt{2}\beta \mc P\over \sqrt{1-\beta^2}},
\end{align}
for some $\mc P$.
We evaluate the first three eigenvalues of the integrals of motion for the Fateev model. We can also similarly calculate higher-order terms.
The eigenvalues $I_s(\mc P)$ for $s=1,3$, and $5$ are obtained as\footnote{ The formulas for $I_1$ and $I_3$ are given in Appendix C of \cite{Lukyanov:2006gv}.}
\begin{align}
I_1(\mc P)&=-\mc P^2+{k\over 8(k+2)}, \\
I_3(\mc P)&= \mc P^4-{5k\over 4(3k+2)}\mc P^2+{k(9k+4Q^2) \over 64(k+2)(3k+2)},
\\
I_5(\mc P)&=-\mc P^6+{35k \over 8(5k+2)} \mc P^4-{7k A_5 \over 64 D_5}\mc P^2
+{B_5\over 512 (k+2) D_5}, 
\end{align}
where 
\begin{align}
    A_5&=315 k^2 +444k +(52k+80) Q^2, \nonumber\\
    B_5&=1975k^4 + 2700 k^3 + (1580 k^3 + 2160 k^2) Q^2 + (352 k^2 + 576 k + 128) Q^4,
    \nonumber\\
    D_5&=(5k+2)(5k+4) (5k+6).
\end{align}
We will refer to these eigenvalues simply as the local integrals of motion when no ambiguity arises. These will be shown to agree with the WKB analysis, once the momentum and charge normalizations are matched in the next section.

The nontrivial integrals of motion in the GKO model can also be described by the higher spin $W$-currents. One can construct the $W$-currents $W_s(z)$ with spins $s=4,6,\dots$, uniquely up to an overall normalization, by the condition that they commute with screening operators \eqref{eq:scr1} and are primary fields. For example, under the normalization of $W_4$ as $W_4=(p_1(p_1(p_1p_1)))+\cdots $, we can express the 
spin-4 conserved current up to the total derivatives as
\begin{align}
    J_4=\lambda W_4+ (TT),
\end{align}
where
\begin{align}
    \lambda=-{a_1^2 [16a_2^2 a_3^2+15(a_1^2+a_3^2)] \over 60a_2^2 a_3^2(6a_1^2-1)}.
\end{align}
The spin-6 $W$-current is obtained from the second-order pole in the OPE $W_4(z)W_4(w)$. We do not discuss their algebraic structure in the present paper, since we focus on the analysis of the integrals of motion.

\section{Integrals of Motion from the WKB Method}
\label{sec:wkb}

In the previous section, we used the free-field realization to compute the eigenvalues of the first few local integrals of motion on the highest-weight state. We now turn to the ODE side of the correspondence to see how the same eigenvalues arise and how the calculation can be extended to higher spin. Babenko and Smirnov related the large-$E$ expansion of the $T$-function to a WKB contour integral and checked the first three charges at $k=2$ \cite{Babenko:2017fmu}. Building on their construction, we show that for a general $k$, each WKB coefficient reduces to a single contour integral times a monic polynomial in $P$. This separates the normalization associated with the contour from the charge eigenvalues that can be compared with the CFT calculation.

\subsection{WKB Expansions}

We begin with the differential equation studied in the parafermionic ODE/IM correspondence of \cite{Lukyanov:2006gv, Dorey:2006an}:
\begin{equation}\label{eq:ode}
\left[-\frac{\mathrm{d}^2}{\mathrm{~d} z^2}+\left(z^{2 \alpha}-E\right)^k+\frac{\ell(\ell+1)}{z^2}\right] \psi(z)=0 .
\end{equation}
The parameters of the ODE are related to those of the coset model by
\begin{equation}
\alpha=\frac{1-\beta^2}{k \beta^2}=\frac{1}{l+2}, \quad \ell+\frac{1}{2}=\frac{2\mc P}{\beta\sqrt{k}}\equiv\nu.
\end{equation}
Here $l$ denotes the level in $SU(2)_k\times SU(2)_l/SU(2)_{k+l}$ coset model, which fixes the exponent $2\alpha$ in the potential. The highest-weight momentum $\mc P$ enters through the centrifugal parameter $\ell$. To make contact with the parameterization in \cite{Babenko:2017fmu}, we also introduce $P=2\mc P/k$. The local exponents of the solution at $z=0$ are $1/2\pm\nu$, so the highest-weight label is encoded in the behavior of the wavefunction near the origin. This relation of parameters allows $\beta$ and the background charge $Q$ to vary continuously away from the discrete value fixed by the coset level $l$, extending our analysis beyond the GKO coset model.

We rescale the coordinate as $z=E^{1 /(2 \alpha)} x$, so that the differential equation becomes
\begin{equation}\label{eq:ode-hbar}
\hbar^2 \psi^{\prime \prime}(x)-\left[\left(x^{2 \alpha}-1\right)^k+\hbar^2 \frac{\ell(\ell+1)}{x^2}\right] \psi(x)=0,
\end{equation}
where $\hbar=E^{-\frac{k}{2\left(1-\beta^2\right)}}$. It is useful to separate the centrifugal term as
\begin{equation}
    \hbar^2 \frac{\ell(\ell+1)}{x^2}=\frac{(\hbar\nu)^2}{x^2}-\frac{\hbar^2}{4x^2}.
\end{equation}
The two terms in this decomposition play different roles in the WKB expansion. To keep this distinction explicit, we introduce an auxiliary parameter $\hbar_{\ri}=\hbar\nu$ and temporarily treat it as independent of $\hbar$. We define
\begin{equation}
    F_0(x)=\left(x^{2\alpha}-1\right)^k, \qquad F(x,\hbar_{\ri})=F_0(x)+\frac{\hbar_{\ri}^2}{x^2}, \qquad F_2(x)=\frac{1}{4x^2},
\end{equation}
so that the rescaled equation reads
\begin{equation}\label{eq:suzuki-ode}
    \hbar^2 \psi^{\prime \prime}(x)-\left[F(x,\hbar_\ri)-F_2(x)\hbar^2\right]\psi(x)=0.
\end{equation}
This type of two-parameter organization closely parallels the Kramers-Langer treatment of a centrifugal potential; see \cite{KoikeSilverstone:2009, Ito:2023cyz} for related discussions. However, it should be emphasized that the auxiliary parameter $\hbar_i$ does not define a different semiclassical limit. Once the WKB recursion is constructed, we restore $\hbar_{\ri}=\hbar\nu$. We adopt the exponential WKB ansatz
\begin{equation}
\psi\left(x, x_0\right)=\exp \left(\frac{1}{\hbar} \int_{x_0}^{x} \mathsf{Y}(x',\hbar_\ri,\hbar)\rd x'\right),
\end{equation}
where $x_0$ is an arbitrary reference point, whose change alters the overall normalization of the wavefunction. Substituting this ansatz into the differential equation \eqref{eq:suzuki-ode} gives the Riccati equation
\begin{equation}\label{eq:riccati-equation}
    \hbar\frac{\rd  \mathsf{Y}}{\rd x}+ \mathsf{Y}^2=F(x,\hbar_\ri)-\hbar^2F_2(x).
\end{equation}
We expand $\mathsf{Y}$ formally in powers of $\hbar$ at fixed $\hbar_\ri$:
\begin{equation}
     \label{eq:y-expansion} \mathsf{Y}(x,\hbar_\ri,\hbar)=\sum_{n=0}^{\infty} \mathsf{y}_n(x,\hbar_\ri)\hbar^n.
\end{equation}
The leading coefficient $\mathsf{y}_0(x,\hbar_\ri)=\pm\sqrt{F(x,\hbar_\ri)}$ selects a sheet of the WKB curve
\begin{equation}
    y^2=F(x,\hbar_{\rm i})
\end{equation}
The higher coefficients are determined recursively by
\begin{equation}\label{eq:riccati-recursion}
 \mathsf{y}_n=-\frac{1}{2 \mathsf{y}_0}\left(\delta_{n, 2} F_2+\mathsf{y}_{n-1}^{\prime}+\sum_{j=1}^{n-1} \mathsf{y}_j \mathsf{y}_{n-j}\right) , \qquad n\geq1.
\end{equation}
Restoring $\hbar_\ri=\hbar\nu$ and re-expanding in $\hbar$, we obtain
\begin{equation}\label{eq:p-expansion}
    \mathsf{P}(x,\hbar):=\mathsf{Y}(x,\hbar\nu,\hbar)=\sum_{n=0}^\infty \mathsf{p}_n(x)\hbar^{n}.
\end{equation}
Choosing the positive sheet, the $0$-th order coefficient is
\begin{equation}
    \mathsf{p}_0(x)=\sqrt{F_0(x)}=\left(x^{2\alpha}-1\right)^{k/2}.
\end{equation}
The classical momentum is therefore independent of the highest-weight label $P$, and the state dependence appears in the quantum corrections.

Since the Riccati equation depends on $\hbar$ only through even powers apart from the derivative term, the WKB series naturally decomposes into even and odd parts:
\begin{equation}
    \mathsf{P}_{\rm even}(x,\hbar)=\sum_{n=0}^\infty \mathsf{p}_{2n}\hbar^{2n}, \qquad \mathsf{P}_{\rm odd}(x,\hbar)=\sum_{n=0}^\infty \mathsf{p}_{2n+1}\hbar^{2n+1}.
\end{equation}
In fact, 
\begin{equation}
    \mathsf{P}_{\rm odd}(x,\hbar)=-\frac{\hbar}{2}\frac{\partial}{\partial x}\log \mathsf{P}_{\rm even}(x,\hbar).
\end{equation}
The odd part is therefore a total derivative of the even part, and consequently the two formal WKB solutions are written as
\begin{equation}
\psi^{ \pm}(x,x_0)\sim\frac{1}{\sqrt{\mathsf{P}_{\rm {even }}(x,\hbar)}} \exp \left( \pm \frac{1}{\hbar} \int_{x_0}^x \mathsf{P}_{\rm {even }}(x',\hbar) \rd x'\right).
\end{equation}
For an oriented contour $\gamma$ on the WKB curve, we define the corresponding quantum WKB period by \footnote{The quantum WKB period is conventionally defined along the closed cycles; here we slightly extend it to apply to both closed cycles and the open contours considered below.}
\begin{equation}
    \Pi_\gamma(\hbar)=\int_\gamma \mathsf{P}_{\rm even}(x,\hbar)\rd x. 
\end{equation}
Its formal expansion is
\begin{equation}\label{eq:pi-expansion}
    \Pi_{\gamma}(\hbar)=\sum_{n=0}^\infty \Pi_\gamma^{(n)}\hbar^{2n}, \qquad \Pi_\gamma^{(n)}=\int_\gamma \mathsf{p}_{2n}(x)\rd x.
\end{equation}
The leading term,
\begin{equation}
    \Pi_\gamma^{(0)}=\int_\gamma \mathsf{p}_{0}(x)\rd x,
\end{equation}
is the classical WKB period, while the higher-order terms encode quantum corrections. After the appropriate phase and normalization are fixed, these corrections reproduce the local integrals of motion; we will explain the details subsequently.

\subsection{WKB Recursion}

Although the Riccati recursion \eqref{eq:riccati-recursion} determines the WKB coefficients $\mathsf{p}_n(x)$ to arbitrary order, directly integrating them becomes cumbersome. However, these expressions can be efficiently reduced by integration by parts into a single master integral at each order in $\hbar$.

After substituting the explicit form of $F_0(x)$, every term contributing to $\mathsf{p}_n(x)$ can be expressed as a linear combination of functions of the form
\begin{equation}
    (x^{2\alpha}-1)^ax^b.
\end{equation}
For an admissible contour $\gamma$ on the covering of the complex $x$-plane, we define
\begin{equation}
    \mathcal{J}_\gamma^{a, b}:=\int_\gamma (x^{2\alpha}-1)^ax^b \rd x.
\end{equation}
Here, admissibility means that all total derivatives generated during the reduction have vanishing boundary contributions:
\begin{equation}\label{eq:vanishing-condition}
    \int_\gamma \rd H(x)=H(x)|_{\partial\gamma}=0.
\end{equation}
For a closed cycle, this holds when $H(x)$ returns to the same value after continuation around the cycle. For an open contour, it follows from the asymptotic behavior of $H(x)$ at the two endpoints; in the application below, the relevant endpoint contributions vanish separately. We initially leave $\gamma$ arbitrary because the algebraic reduction depends only on this admissibility condition, rather than on the detailed geometry of the contour. For every admissible contour, the master integrals satisfy
\begin{equation}
\begin{aligned}
& \mathcal{J}_\gamma^{a-1, b}=-\left(1+\frac{b+1}{2\alpha a}\right) \mathcal{J}_\gamma^{a, b}, \\
& \mathcal{J}_\gamma^{a+1, b}=-\frac{2\alpha(a+1)}{2\alpha(a+1)+b+1} \mathcal{J}_\gamma^{a, b}, \\
& \mathcal{J}_\gamma^{a, b+2\alpha}=\frac{b+1}{b+1+2\alpha(a+1)} \mathcal{J}_\gamma^{a, b}.
\end{aligned}
\end{equation}
These relations follow by integrating the total derivative
\begin{equation}
     \frac{\rd}{\rd x}\left[\left(x^{2\alpha}-1\right)^a x^b\right]=2a\left(x^{2\alpha}-1\right)^{a-1} \alpha x^{2\alpha-1+b}  +b\left(x^{2\alpha}-1\right)^a x^{b-1},
\end{equation}
along $\gamma$, together with the elementary identity
\begin{equation}
     \left(x^{2\alpha}-1\right)^a x^b=\left(x^{2\alpha}-1\right)^{a-1} x^{2\alpha+b}-\left(x^{2\alpha}-1\right)^{a-1} x^{b}.
\end{equation}
The identities hold directly whenever the displayed denominators are nonzero and extend to other parameter values by taking the appropriate limit. Once the branches have been fixed, no further geometric information about $\gamma$ is required for the algebraic reduction. By repeatedly applying these identities, all integrals arising from $\mathsf{p}_{2n}(x)$ at order $\hbar^{2n}$ can be reduced to the single basis integral
\begin{equation}
    \mc J_\gamma^{-\frac{(2n-1)k}{2},-2n}, \qquad n\geq1.
\end{equation}
The corresponding WKB coefficient consequently factorizes as
\begin{equation}\label{eq:wkb-period}
    \Pi_\gamma^{(n)}=\binom{\frac{1}{2}}{n} \frac{k^n}{\beta^{2 n}} \mc J_\gamma^{-\frac{(2 n-1) k}{2},-2 n} I_{2n-1}(P), \qquad n \geq 1 ,
\end{equation}
where
\begin{equation}
\binom{\frac{1}{2}}{n}=(-1)^{n-1} \frac{\Gamma\left(n-\frac{1}{2}\right)}{2 \sqrt{\pi} \Gamma(n+1)}.
\end{equation}
All dependence on the contour is contained in the master integrals \eqref{eq:wkb-period}. The remaining factor $I_{2n-1}(P)$ is a contour-independent monic polynomial in $P$. The first three polynomials are
\begin{align}
I_1(P) &= P^2 - \frac{1}{2 k (k+2)}, \\
I_3(P) &= P^4 - \frac{5 P^2}{3 k^2+2 k} + \frac{9 k+4 Q^2}{4 k^3 (k+2) (3 k+2)}, \\
I_5(P) &= P^6 - \frac{35 P^4}{10 k^2+4 k} + \frac{7 P^2 \left(315 k^2+k \left(52 Q^2+444\right)+80 Q^2\right)}{4 k^3 (5 k+2) (5 k+4) (5 k+6)} \notag \\
&\quad - \frac{1}{8 k^6 (k+2) (5 k+2) (5 k+4) (5 k+6)} \notag \\
&\qquad \times \Big[ 1975 k^4+20 k^3 \left(79 Q^2+135\right)+16 k^2 Q^2 \left(22 Q^2+135\right)+576 k Q^4+128 Q^4 \Big], 
\end{align}
where $Q$ is defined in terms of the coupling $\beta$ as \eqref{eq:Q-beta-relation}. These expressions agree with the results in \cite{Babenko:2017fmu} for $k=2$. After matching the momentum and normalizations as follows, they are identified with the eigenvalues of the local integrals of motion obtained from the CFT calculation.
\begin{equation}
I_{2 n-1}^{\mathrm{WKB}}(P)=(-1)^n\left(\frac{2}{k}\right)^{2 n} I_{2 n-1}^{\mathrm{CFT}}\left(\mc P\right),
\end{equation}
where $\mc P=kP/2$, as defined at the beginning of this section.
In particular, the effective central charge is proportional to the first integral of motion:
\begin{equation}
    c_{\mathrm{eff}}(P)\equiv c-24\Delta(\mc P)=24I_1^{\mathrm{CFT}}\left(\mc P\right)= -6k^2 I_1^{\mathrm{WKB}}(P) =
    \frac{3k}{k+2}-6k^2P^2.
\end{equation}
Here $\Delta(\mc P)$ is the $L_0$ eigenvalue of the highest-weight state. The central charge $c$, computed in Section \ref{sec:coset-CFT}, is a property of the CFT and does not depend on the states. This provides another link with the CFT calculation; moreover, $c_{\rm eff}$ is a quantity that we will recover independently from the Suzuki equations. To lighten the notation, we will simply write $I_{2n-1}(P)$ for $I_{2n-1}^{\rm WKB}(P)$ in later sections.

The same recursion then gives access to higher spins without requiring an explicit construction of each conserved current. The WKB recursion separates naturally into two components: a universal polynomial $I_{2n-1}(P)$, which contains the CFT data, and a contour-dependent master integral, which fixes the phase and normalization appropriate to the chosen WKB period.

Several properties of these eigenvalues are particularly transparent on the ODE side.
\begin{enumerate}
\item Every monic local integral of motion is an even polynomial in $P$.
\begin{equation}
    I_{2n-1}(-P)=I_{2n-1}(P), \qquad 
    I_{2n-1}(P)=P^{2n}+\mc O\left(P^{2n-2}\right).
\end{equation}
This parity follows directly from the symmetry $\ell\longleftrightarrow-\ell-1$ of the ODE, under which P changes sign.
    \item For $k=1$, the eigenvalues at the free-fermion point $\beta^2=1/2$ are given in terms of Bernoulli polynomials:
\begin{equation}
\left.I_{2 n-1}(P)\right|_{k=1, \beta^2=1 / 2}=2^n B_{2 n}\left(\frac{1}{2}+\frac{P}{\sqrt{2}}\right), \quad n \geq 1,
\end{equation}
where $B_{2n}(x)$ denotes the Bernoulli polynomial. With the convention $I_{-1}=1$, the complete sequence is encoded in the generating function
\begin{equation}\label{eq:generating-function}
F(t, P) \equiv \sum_{n=0}^{\infty} I_{2 n-1}(P) \frac{t^{2 n}}{(2 n)!}=\frac{\sqrt{2} t \cosh (P t)}{2 \sinh (t / \sqrt{2})} .
\end{equation}
From the ODE perspective, the differential equation at this point reduces to the radial harmonic oscillator and can be solved in terms of confluent hypergeometric functions. The invariance under $P\mapsto-P$ is also manifest from the reflection identity,
\begin{equation}
    B_{2n}(1-x)=B_{2n}(x).
\end{equation}
More importantly, this generating function gives a hint for the resurgence analysis at this special point below.
\item For arbitrary $k$, another simplification occurs at $\beta^2=2/(k+2)$. At this coupling, all the eigenvalues contain a common factor:
\begin{equation}
I_{2 n-1}(P)=\left(P^2-\frac{1}{2 k(k+2)}\right) R_{n-1}\left(P^2\right),
\end{equation}
for some polynomial $R_{n-1}$ of degree $n-1$. Consequently,
\begin{equation}
    I_{2n-1}(P)=0,\qquad n\geq1,
\end{equation}
when 
\begin{equation}
    P^2=\frac{1}{2k(k+2)}.
\end{equation}
This property follows from the observation that at these special values of $\beta^2$ and $P$, the ODE \eqref{eq:ode-hbar} becomes
\begin{equation}
\left[-\hbar^2\frac{\mathrm{d}^2}{\mathrm{d} x^2}+(x-1)^k\right] \psi(x)=0 .
\end{equation}
After the shift $x\to x+1$, the potential becomes a homogeneous monomial. The higher-order WKB differentials relevant to the local integrals of motion then reduce to total derivatives, and their admissible contour integrals vanish.

\item The dependence on $\beta$ enters the polynomial only through $Q^2$, and is therefore invariant under the duality $\beta\mapsto\beta^{-1}$ at fixed $P$ as expected. However, this duality is not shared by the full WKB coefficients $\Pi_\gamma^{(n)}$. Furthermore, the first subleading coefficient of every monic polynomial is independent of $\beta$. More precisely, 
\begin{equation}
I_{2 n-1}(P)=P^{2 n}-\frac{n(2 n-1)(2 n+1)}{6 k((2 n-1) k+2)} P^{2 n-2}+\text { lower powers of } P .
\end{equation}
The dependence on $Q^2$, and hence on $\beta$, first appears among the lower powers of $P$.

\end{enumerate}

\begin{figure}
    \centering
    \begin{tikzpicture}[
  x=1cm,
  y=1cm,
  >=Stealth
]

  \draw[thin,gray!65]
    (0.15,0) -- (7.05,0);

  \node[above,text=DeepBlue,font=\small]
    at (6.85,0.98) {\(x\)};

  \fill[red!80!black]
    (0.70,0) circle (2.2pt);

  \node[below=1.5mm,text=red!80!black,font=\scriptsize]
    at (0.70,0) {\(0\)};

  \fill[SoftGreen!80!black]
    (1.65,0) circle (2.2pt);

  \node[below=1.5mm,text=SoftGreen!70!black,font=\scriptsize]
    at (1.65,0) {\(1\)};

  \draw[very thick,WarmOrange]
    (6.55,0.55)
    -- (1.62,0.55)
    .. controls (0.78,0.55) and (0.78,-0.55) ..
    (1.62,-0.55)
    -- (6.55,-0.55);

  \draw[
    very thick,
    WarmOrange,
    -{Stealth[length=2mm]}
  ]
    (4.65,0.55) -- (3.80,0.55);

  \draw[
    very thick,
    WarmOrange,
    -{Stealth[length=2mm]}
  ]
    (3.80,-0.55) -- (4.65,-0.55);

  \node[
    above=1mm,
    text=WarmOrange,
    font=\small
  ]
    at (2.10,0.55) {\(\mathcal C\)};

  \node[
    right,
    text=DeepBlue,
    font=\small
  ]
    at (6.55,0.55)
    {\(\infty\cdot\mathrm e^{+\mathrm i0}\!\)};

  \node[
    right,
    text=DeepBlue,
    font=\small
  ]
    at (6.55,-0.55)
    {\(\infty\cdot\mathrm e^{-\mathrm i0}\!\)};

\end{tikzpicture}
    \caption{The Pochhammer contour $\mc C$. It starts from infinity above the positive real axis, encircles the turning point at $x=1$, and returns to infinity below the axis.}
    \label{fig:Pochhammer-contour}
\end{figure}
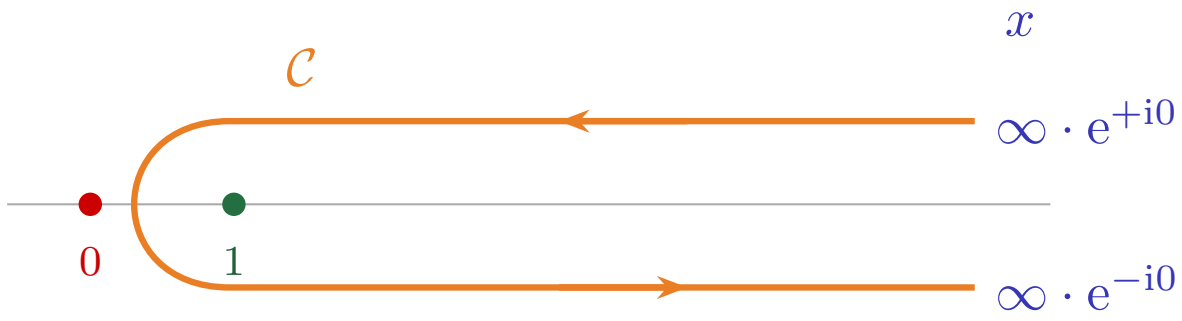

We now choose a specific contour $\mc C$, known as the Pochhammer contour, whose WKB expansion of the quantum period is related to the asymptotic expansion of $\log T_k$. As in \cite{Babenko:2017fmu}, also shown in Figure \ref{fig:Pochhammer-contour}, it runs from infinity above the positive real axis, passes around $x=1$, and returns to infinity below the axis. The asymptotic behavior at the two endpoints ensures that $\mc C$ satisfies the admissibility condition required for the integration-by-parts reduction. For this contour, the master integral is
\begin{equation}\label{eq:contour-integral}
\mathcal{J}_{\mc C}^{a, b}=-\frac{\pi \ri}{\alpha} \re^{\pi \mathrm{i} a} \frac{\Gamma\left(-a-\frac{b+1}{2\alpha}\right)}{\Gamma(-a) \Gamma\left(1-\frac{b+1}{2\alpha}\right)}.
\end{equation}
The expression is obtained in a convergence domain and extended by meromorphic continuation. The coefficients of the quantum period associated with $\mc C$ therefore take the explicit form
\begin{equation}
    \Pi_{\mc C}^{(n)}=\binom{\frac{1}{2}}{n} \frac{k^n}{\beta^{2 n}} \mc J_{\mc C}^{-\frac{(2 n-1) k}{2},-2 n} I_{2n-1}(P), \qquad n\geq1.
\end{equation}
This equality completes the perturbative identification between the WKB periods and the local integrals of motion: the contour dependence is isolated in the master integral, while the remaining polynomial is precisely $I_{2n-1}(P)$. The resulting WKB series is, however, generally asymptotic rather than convergent. We therefore turn next to its resurgence structure and large-order behavior, which reveals the non-perturbative information encoded by its Borel singularities. This ultimately suggests a relationship between the quantum WKB period $\Pi_{\mc C}(\hbar)$ and the function $T_k$. 

Before that, let us comment on the classical WKB period $\Pi_{\mathcal{C}}^{(0)}=\int_{\mathcal{C}}\left(x^{2 \alpha}-1\right)^{k / 2} \mathrm{~d} x$. For even $k$, it vanishes because the two segments of the contour $\mc C$ give opposite contributions. For odd $k$, the integral itself diverges, but the quantum corrections and asymptotic behaviors remain unchanged. In fact, this classical period is related to the normalization of the function $T_k$ discussed in the next sections. We can define a reduced period by subtracting the classical term without affecting the results. For simplicity, we can take the classical period to vanish uniformly for both even and odd $k$, which is consistent with the $T_k$ convention used later.

\subsection{Large-order Behaviors}

The WKB series determines the eigenvalues order by order, but terms exponentially small in $\hbar$ are invisible at any fixed order. In exact WKB analysis, classical actions govern such terms and characterize the factorial growth of the perturbative coefficients. Their locations in the Borel plane also determine which resummation directions encounter Stokes discontinuities. This is why the large-order calculation provides information beyond the individual charge eigenvalues. 

For the quantum period introduced above, we define its Borel transform by
\begin{equation}
    \widehat{\Pi}_{\gamma}(\zeta)=\sum_{n=0}^\infty \frac{1}{(2n)!}\Pi_{\gamma}^{(n)}\zeta^{2n}.
\end{equation}
The factorial denominator removes the leading growth of the WKB coefficients. Consequently, $\widehat{\Pi}_{\gamma}(\zeta)$ is analytic near the origin and generically has a finite radius of convergence determined by its nearest Borel singularity. Supposing that the Borel transform admits analytic continuation along the ray $\arg \zeta=\varphi$, its directional Borel resummation is defined by
\begin{equation}
  s_{\varphi}\Pi_{\gamma}(\hbar)
  =
  \frac{1}{\hbar}
  \int_{0}^{\mathrm e^{\mathrm i\varphi}\infty}
  \mathrm e^{-\zeta/\hbar}
  \widehat{\Pi}_{\gamma}(\zeta)\,\mathrm d\zeta,
  \qquad
  |\arg\hbar-\varphi|<\frac{\pi}{2}.
  \label{eq:directional-borel-sum}
\end{equation}
When \(\hbar=|\hbar|\re^{\mathrm i\varphi}\), it can equivalently be written as
\begin{equation}
  s_{\varphi}\Pi_{\gamma}(\hbar)
  =
  \frac{1}{|\hbar|}
  \int_{0}^{\infty}
  \mathrm e^{-t/|\hbar|}
  \widehat{\Pi}_{\gamma}
  \bigl(\mathrm e^{\mathrm i\varphi}t\bigr)\,\mathrm dt.
\end{equation}
For sufficiently small $|\hbar|$ in the sector $|\arg\hbar-\varphi|<\pi/2$, this defines an analytic function with the original WKB series as its asymptotic expansion. In this sense, it resums the divergent series into a well-defined function. Although a Borel resummation in closed form is generally difficult to obtain, the large-order behavior of the coefficients already contains much information about the location and nature of the Borel singularities.

A particularly instructive example is provided by $k=1$ at the free-fermion point $\beta^2=1/2$, where both the Borel transform and its resummation can be computed explicitly. For the contour $\mc C$, the classical contribution $\Pi_{\mc C}^{(0)}$ vanishes and the higher-order coefficients take the form
\begin{equation}\label{eq:free-fermion-period}
\Pi_{\mathcal{C}}^{(n)}=-\frac{2^{3 n-2}}{n(2 n-1)} I_{2 n-1}(P) .
\end{equation}
Using the Fourier expansion of the Bernoulli polynomials, these coefficients admit the alternative representation
\begin{equation}
\Pi_{\mathcal{C}}^{(n)}=\Gamma(2 n-1) \sum_{j=1}^{\infty} \frac{c_{j}}{A_{j}^{2 n}},
\end{equation}
where
\begin{equation}
A_{j}=\frac{\ri \pi j}{2}, \qquad c_{j}=(-1)^{j} \cos (\pi j\nu) .
\end{equation}
For generic $\nu$, the term with $j=1$ dominates at large $n$, giving
\begin{equation}
\Pi_{\mathcal{C}}^{(n)} \sim-\cos (\pi \nu) \frac{\Gamma(2 n-1)}{A_1^{2 n}},
\end{equation}
The factor $\Gamma(2n-1)$ displays the factorial growth characteristic of the even WKB expansion. The Borel transform can be obtained explicitly from the generating function $F(t,P)$:
\begin{equation}
\widehat{\Pi}_{\mathcal{C}}(\zeta)=-\frac{1}{2} \int_0^{2 \sqrt{2} \zeta} \frac{2 \sqrt{2} \zeta-t}{t^2}[F(t, P)-1] \rd t,
\end{equation}
Equivalently, it can be written as
\begin{equation}
\widehat{\Pi}_{\mathcal{C}}(\zeta)=\sum_{j=1}^{\infty}c_j g\left(\frac{\zeta}{A_{j}}\right),
\end{equation}
where
\begin{equation}
g(z)=\frac{1}{2}[(1+z) \log (1+z)+(1-z) \log (1-z)] .
\end{equation}
This representation makes the singularity structure manifest. The Borel singularities are located at
\begin{equation}
\zeta= \pm A_{j}= \pm \frac{\ri \pi j}{2} .
\end{equation}
Near $\zeta=A_j$, the singular part is
\begin{equation}
\widehat{\Pi}_{\mathcal{C}}(\zeta)=\text { regular terms}+\frac{c_{j}}{2}\left(1-\frac{\zeta}{A_{j}}\right) \log \left(1-\frac{\zeta}{A_{j}}\right)+\cdots .
\end{equation}
The singularities are thus logarithmic branch points rather than simple poles. Whenever $\cos\left(\pi\ri\nu\right)=0$, the corresponding branch point is absent. In particular, for $\nu=1/2$, all odd-$j$ singularities disappear, and the nearest remaining pairs are located at $\zeta=\pm A_2=\pm\ri\pi$. 

\begin{figure}[t]
    \centering
    \includegraphics[width=0.65\linewidth]{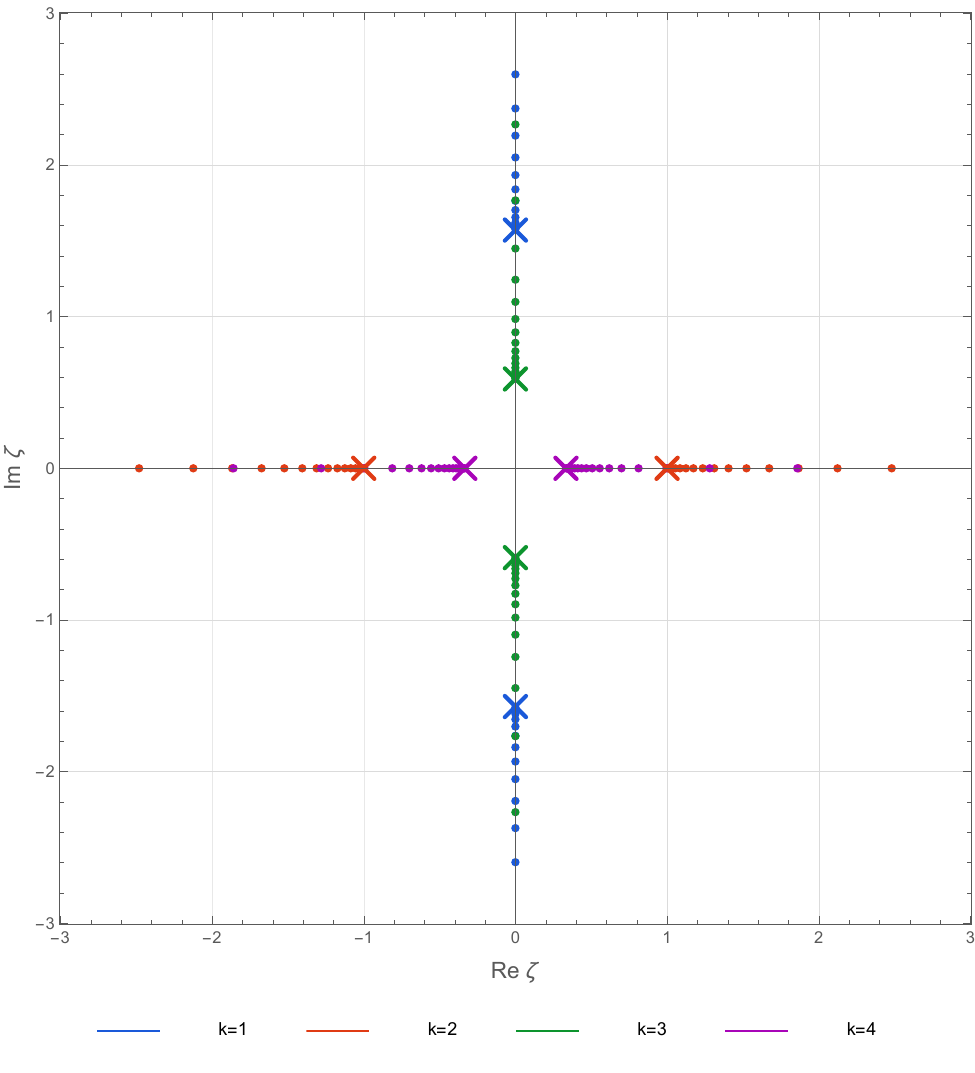}
    \caption{Borel–Pad{\'e} singularity structure at $\beta^2=1/2$ for $k=1,2,3,4$. The colored dots denote Pad{\'e} poles, while the crosses mark the classical periods that predict the leading Borel singularities. These pole patterns are consistent with cuts issuing from the predicted locations. The momentum $P$ takes values $2/5,\ 1/5,\ 3/25,\ 2/25$ for $k=1,2,3,4$, respectively.}
    \label{fig:borel-pade}
\end{figure}

At the free-fermion point, all Borel singularities lie on the imaginary axis. The positive real direction is therefore free of singularities, and the quantum WKB period is Borel-summable along $\varphi=0$ for real positive $\hbar$. Its Borel resummation can be evaluated exactly:
\begin{equation}\label{eq:free-fermion-resummation}
s_0 \Pi_{\mathcal{C}}(\hbar)=-2 \hbar \mathcal{A}\left(\frac{1}{4 \hbar}, a\right), \qquad a=\frac{1}{2}+\frac{P}{\sqrt{2}},
\end{equation}
where
\begin{equation}
\mathcal{A}(z, a)=\frac{1}{2}[\log \Gamma(z+a)+\log \Gamma(z+1-a)]-z \log z+z-\frac{1}{2} \log (2 \pi) .
\end{equation}
The Borel resummation of the Voros coefficient related to the Bernoulli polynomial appears in \cite{Iwaki:2021zif}. This closed expression provides an exact nonperturbative completion of the formal WKB period in this special case. For generic $k$ and $\beta$, a closed expression for the Borel transform is generally unavailable. Nevertheless, the WKB coefficients are expected to exhibit a resurgent large-order expansion of the form
\begin{equation}
\Pi_{\mathcal{C}}^{(n)} \sim \Gamma(2 n-1) \sum_{j=1}^\infty\frac{\mathcal{C}_j(P ; k, \beta)}{A_j^{2 n}}\left(1+\mathcal{O}\left(n^{-1}\right)\right),
\end{equation}
Here $A_j$ are classical actions associated with the relevant WKB cycles, ordered according to their absolute values. They need not, in general, be integer multiples of a single fundamental action. In the present problem, the leading action $A_1$ is identified with the classical WKB period introduced as the mass period $\Pi_{\gamma_b}^{(0)}$ in Section \ref{sec:suzuki}. The large-order relation predicts Borel singularities at
\begin{equation}
    \zeta=\pm A_j.
\end{equation}
If the leading large-order contribution associated with $A_j$ is governed by $\mc C_j$, the local behavior near $\zeta=A_j$ takes the form
\begin{equation}
\widehat{\Pi}_{\mathcal{C}}(\zeta)=\text { regular terms}+\frac{\mathcal{C}_j}{2}\left(1-\frac{\zeta}{A_j}\right) \log \left(1-\frac{\zeta}{A_j}\right)+\cdots .
\end{equation}
The predicted singularity structure can be investigated numerically using Borel–Pad{\'e} approximants. The poles of a finite-order Pad{\'e} approximant accumulate along the branch cuts issuing from the logarithmic branch points, while the endpoints of these accumulations agree with the corresponding classical actions. This gives numerical evidence for the leading singularities in the cases studied, while leaving the full Stokes structure at general coupling to be established. A representative example is shown in Figure \ref{fig:borel-pade}.

The WKB analysis has so far used the ODE locally, producing formal quantum WKB periods and their Borel singularities. The same differential equation also contains exact global information through the connection problem among its Stokes sectors. We now turn from the semiclassical WKB expansion to this global Stokes data and show how it generates the $T$-, $Q$-, and $Y$-functions of the coset model. It leads to the Suzuki equations, providing a non-perturbative description against the asymptotic WKB series.

\section{Functional Relations from ODE}
\label{sec:functional-relations}
In this section, we study the functional relations satisfied by the Wronskians of the asymptotic solutions at infinity, called the $T$-system. Then we construct the $Y$-functions from the cross ratios of the $T$-functions, which satisfy the $Y$-system. The $Y$-system takes the form of an infinite number of relations for the $Y$-functions in general. We will recast them as a finite system in terms of the $Q$-functions and the Baxter $T$-$Q$ relations.

\subsection{$T$-/$Y$-system}

We consider the asymptotic solution of the ODE \eqref{eq:ode} at infinity. For $|z|\to\infty$ there exists, up to normalization, a unique solution that is subdominant in the Stokes sector containing the positive real axis. We denote this solution by $y_0(z,E)$, whose leading behavior as $z\to\infty$ is \footnote{
Depending on the choices of $\alpha$ and $k$, a simple pole may appear in the expansion $(z^{2\alpha}-E)^{k/2}= z^{\alpha k}-\frac{kE}{2}z^{\alpha(k-2)}+{\cal O}(z^{\alpha(k-4)})$, whose integration will contribute an extra term in the asymptotic behavior. For simplicity, we will only use this asymptotic solution away from these special values in this section. We will comment on these special cases in Section \ref{sec:suzuki}.
\label{ft:footnote}
}
\begin{equation}\label{eq:asysol1}
y_0(z, E) \sim \frac{z^{-\alpha k / 2}}{\sqrt{2\ri}} \exp \left[-\frac{z^{\alpha k+1}}{\alpha k+1}\right], \quad|\arg z|<\frac{\pi}{2(\alpha k+1)} .
\end{equation}
The differential equation is invariant under the Symanzik rotation
\begin{equation}
(z, E, \ell) \longmapsto\left(\omega z, \omega^{2 \alpha} E, \ell\right), \qquad \omega=\exp \left(\frac{\pi \mathrm{i}}{\alpha k+1}\right) .
\end{equation}
It therefore generates a subdominant solution in the Stokes sector ${\cal S}_j$
\begin{equation}\label{eq:ysolution}
y_j(z, E)=\omega^{j / 2} y_0\left(\omega^{-j} z, \omega^{-2 \alpha j} E\right), \quad j \in \mathbb{Z} .
\end{equation}
Here, ${\cal S}_j$ is defined by
\begin{equation}
\mathcal{S}_j=\left\{z\in \mb C: \left|\arg z-\frac{\pi j}{\alpha k+1}\right|<\frac{\pi}{2(\alpha k+1)} \right\}.
\end{equation}
We denote the Wronskian of two such solutions by
\begin{equation}
    W_{i,j}(E)=W[y_i,y_j](E):=y_i(z,E)\partial_z y_j(z,E)-y_j(z,E)\partial_z y_i(z,E).
\end{equation}
The Wronskian is independent of $z$. We have chosen the normalization of the solutions of \eqref{eq:asysol1} such that
\begin{equation}
    W_{j,j+1}(E)=1.
\end{equation}
The solution $y_j(z,E)$ can then be expanded in the basis $(y_0,y_1)$ as
\begin{equation}\label{eq:yj-in-y0y1}
    y_j(z,E)=W_{0,j}(E)y_1(z,E)-W_{1,j}(E)y_0(z,E).
\end{equation}
Under the Symanzik rotation, we have
\begin{equation}
    \label{eq:wrelation}W_{i,j}\left(\omega^{-2\alpha}E\right)=W_{i+1,j+1}(E).
\end{equation}
The Wronskians also satisfy the Plücker identity
\begin{equation}\label{eq:plucker}
    W_{a,c}(E)W_{b,d}(E)=W_{a,b}(E)W_{c,d}(E)+W_{a,d}(E)W_{b,c}(E).
\end{equation}
We define the $T$-functions by
\begin{equation}
    T_s(E)=W_{0,s+1}\left(\omega^{\alpha(s+1)}E\right), \qquad T_0(E)=1,
\end{equation}
where $s$ is an integer. Combining the Plücker identity with the Symanzik covariance of the Wronskians yields the $T$-system
\begin{equation}\label{eq:tsystem}
    T_{s}\left(\omega^{-\alpha}E\right)T_{s}\left(\omega^{\alpha}E\right)=1+T_{s-1}(E)T_{s+1}(E).
\end{equation}
The associated $Y$-functions are defined by
\begin{equation}\label{eq:y-in-t}
    Y_s(E)=T_{s-1}(E)T_{s+1}(E), \qquad Y_0(E)=0.
\end{equation}
It follows immediately from the $T$-system \eqref{eq:tsystem} that
\begin{equation}\label{eq:ysystem0}
    Y_s\left(\omega^{-\alpha}E\right)Y_s\left(\omega^{\alpha}E\right)=\left(1+Y_{s-1}(E)\right)\left(1+Y_{s+1}(E)\right).
\end{equation}
We introduce the rapidity variable $\theta$ through
\begin{equation}\label{eq:e-theta-relation}
E=\exp \left(\frac{2 \alpha}{\alpha k+1} \theta\right).
\end{equation}
With this parameterization, the relation
\begin{equation}
    \omega^{ \pm \alpha} E(\theta)=E\left(\theta \pm \frac{\pi \ri}{2}\right)
\end{equation}
holds.
Then, the $Y$-system \eqref{eq:ysystem0} takes the standard form
\begin{equation}
Y_s\left(\theta+\frac{\pi \ri}{2}\right) Y_s\left(\theta-\frac{\pi \ri}{2}\right)=\left(1+Y_{s-1}(\theta)\right)\left(1+Y_{s+1}(\theta)\right).
\end{equation}
At this stage the system is defined for non-negative integers $s$. Its truncation to a finite functional system follows from the additional relation associated with the regular singularity at $z=0$, which will be discussed below.

\subsection{$T$-$Q$ Relation}
The origin $z=0$ is a regular singular point of the differential equation. For generic $\ell$, there exist two independent Frobenius solutions normalized as
\begin{equation}
       \psi_{+}(z,E)=z^{\ell+1}+{\cal O}(z^{\ell+3}),\quad\psi_{-}(z,E)=z^{-\ell}+{\cal O}(z^{-\ell+2}).
\end{equation}
Their Wronskian is 
\begin{equation}
    W[\psi_+,\psi_-]=-(2\ell+1).
\end{equation}
Expanding the canonical solution $y_0(z, E)$ at infinity in the Frobenius basis gives the relation
\begin{equation}
        y_{0}(z,E)=\frac{W[y_{0},\psi_{-}]}{W[\psi_{+},\psi_{-}]}\psi_{+}(z,E)-\frac{W[y_{0},\psi_{+}]}{W[\psi_{+},\psi_{-}]}\psi_{-}(z,E).
\end{equation}
We thus define the two $Q$-functions by
\begin{equation}
    Q_{\pm}(E):=W[y_{0},\psi_{\pm}].
\end{equation}
Up to an $E$-independent normalization, these functions are the spectral determinants associated with the two possible boundary conditions at the regular singular point. Using the above definition, the connection formula is written as
\begin{equation}
        (2\ell+1)y_{0}(z,E)=Q_{+}(E)\psi_{-}(z,E)-Q_{-}(E)\psi_{+}(z,E).
\end{equation}
The rotated solutions satisfy a similar relation,
\begin{equation}\label{eq:connf1}
     (2\ell+1)y_{j}(z,E)=\omega^{j(\ell+\frac{1}{2})}Q_{+}(\omega^{-2\alpha j}E)\psi_{-}(z,E)-\omega^{-j(\ell+\frac{1}{2})}Q_{-}(\omega^{-2\alpha j}E)\psi_{+}(z,E),
\end{equation}
for an integer $j$. Taking the Wronskian with $\psi_\pm(z,E)$ gives the compact identity
    \begin{equation}\label{eq:yj-psi}
        W[y_{j}(z,E),\psi_{\pm}(z,E)]=\omega^{\pm j(\ell+\frac{1}{2})}Q_{\pm}(\omega^{-2\alpha j}E).
    \end{equation}

We next discuss Baxter's $T$-$Q$ relation and its generalization. To do this, we specialize the relation \eqref{eq:yj-in-y0y1} among the canonical solutions to $j=-k$. The expansion of $y_{-k}$ in the basis $(y_0,y_1)$ reads
 \begin{equation}
     y_{-k}(z,E)=-W_{1,-k}(E)y_{0}(z,E)+W_{0,-k}(E)y_{1}(z,E),
 \end{equation}
whose Wronskian with $\psi_\pm(z,E)$ leads to
\begin{equation}
    \omega^{\mp k(\ell+\frac{1}{2})}Q_{\pm}(\omega^{2\alpha k}E)=-W_{1,-k}(E)Q_{\pm}(E)+W_{0,-k}(E)\omega^{\pm(\ell+\frac{1}{2})}Q_{\pm}(\omega^{-2\alpha}E).
\end{equation}
By using the identity \eqref{eq:yj-psi} and expressing the Wronskians in terms of the $T$-functions, we obtain
\begin{equation}\label{eq:tq-relation}
    T_{k}(\omega^{(k-1)\alpha}E)Q_{\pm}(E)=\omega^{\mp k(\ell+\frac{1}{2})}Q_{\pm}(\omega^{2\alpha k}E)+\omega^{\pm(\ell+\frac{1}{2})}T_{k-1}(\omega^{k\alpha}E)Q_{\pm}(\omega^{-2\alpha}E).
\end{equation}
This is the generalized $T$-$Q$ relation for the present ODE.  It relates the two spectral determinants $Q_\pm$ to the $T$-functions. For $k=1$, one has $T_0=1$, and the relation reduces to the usual Baxter $T$-$Q$ relation
\begin{equation}
    T_{1}(E)Q_{\pm}(E)=\omega^{\mp(\ell+\frac{1}{2})}Q_{\pm}(\omega^{2\alpha}E)+\omega^{\pm(\ell+\frac{1}{2})}Q_{\pm}(\omega^{-2\alpha}E).
\end{equation}
Whenever $Q_{\pm}(E)\neq0$, $T_1(E)$ can therefore be reconstructed as
\begin{equation}\label{eq:T1-in-Q}
    T_{1}(E)=\omega^{\mp(\ell+\frac{1}{2})}\frac{Q_{\pm}(\omega^{2\alpha}E)}{Q_{\pm}(E)}+\omega^{\pm(\ell+\frac{1}{2})}\frac{Q_{\pm}(\omega^{-2\alpha}E)}{Q_{\pm}(E)}.
\end{equation}
Either choice of sign gives the same function $T_1(E)$.

\subsection{Finite Functional Relations}
We now use the generalized $T$-$Q$ relation to construct a finite closed system of functional equations.  Replacing $E$ by $\omega^{-k\alpha}E$ and $\omega^{(2-k)\alpha}E$, respectively, in \eqref{eq:tq-relation} gives
\begin{equation}\label{eq:TQ-E}
    \begin{aligned}
        T_{k}(\omega^{-\alpha}E)&=\omega^{\mp k\left(\ell+\frac{1}{2}\right)}\frac{Q_{\pm}(\omega^{k\alpha}E)}{Q_{\pm}(\omega^{-k\alpha}E)}\Big(1+\omega^{\pm(k+1)\left(\ell+\frac{1}{2}\right)}\frac{Q_{\pm}(\omega^{-(k+2)\alpha}E)}{Q_{\pm}(\omega^{k\alpha}E)}T_{k-1}(E)\Big),\\T_{k}(\omega^{\alpha}E)&=\omega^{\pm k\left(\ell+\frac{1}{2}\right)}\frac{Q_{\pm}(\omega^{-k\alpha}E)}{Q_{\pm}(\omega^{k\alpha}E)}\Big(1+\omega^{\mp(k+1)\left(\ell+\frac{1}{2}\right)}\frac{Q_{\pm}(\omega^{(k+2)\alpha}E)}{Q_{\pm}(\omega^{-k\alpha}E)}T_{k-1}(E)\Big).
    \end{aligned}
\end{equation}
We introduce two auxiliary functions by
\begin{align}
b_k(E)
&=
\omega^{\mp(k+1)\left(\ell+\frac12\right)}
\frac{
Q_\pm(\omega^{(k+2)\alpha}E)
}{
Q_\pm(\omega^{-k\alpha}E)
}
T_{k-1}(E),
\label{eq:b-E}
\\
\widehat b_k(E)
&=
\omega^{\pm(k+1)\left(\ell+\frac12\right)}
\frac{
Q_\pm(\omega^{-(k+2)\alpha}E)
}{
Q_\pm(\omega^{k\alpha}E)
}
T_{k-1}(E).
\label{eq:bhat-E}
\end{align}
In terms of these functions, the two $T$-$Q$ relations factorize as
\begin{align}
T_k(\omega^{-\alpha}E)
&=
\omega^{\mp k\left(\ell+\frac12\right)}
\frac{
Q_\pm(\omega^{k\alpha}E)
}{
Q_\pm(\omega^{-k\alpha}E)
}
\bigl(1+\widehat b_k(E)\bigr),
\label{eq:Tk-in-bhat}
\\
T_k(\omega^\alpha E)
&=
\omega^{\pm k\left(\ell+\frac12\right)}
\frac{
Q_\pm(\omega^{-k\alpha}E)
}{
Q_\pm(\omega^{k\alpha}E)
}
\bigl(1+b_k(E)\bigr).
\label{eq:Tk-in-b}
\end{align}
Multiplying these equations cancels both the phase factors and the ratios of $Q$-functions, yielding
\begin{equation}
    T_k(\omega^{-\alpha}E)T_k(\omega^\alpha E)
    =
    (1+b_k(E))(1+\widehat b_k(E)).
    \label{eq:Tk-product-E}
\end{equation}
Using \eqref{eq:y-in-t} together with the $T$-system \eqref{eq:tsystem}, we obtain
\begin{equation}
Y_{k-1}(\omega^{-\alpha}E)
Y_{k-1}(\omega^\alpha E)=
(1+Y_{k-2}(E))
(1+b_k(E))(1+\widehat b_k(E)).
\end{equation}
A further relation is needed to close the system. To derive it, we shift the argument $E$ to $\omega^{-\alpha}E$ in \eqref{eq:b-E} and to $\omega^{\alpha}E$ in \eqref{eq:bhat-E}, respectively. Multiplying the resulting expressions cancels the $Q$-function ratios and the phase factor, leading to 
\begin{equation}\label{eq:b-closure-E}
b_k(\omega^{-\alpha}E)\widehat b_k(\omega^\alpha E)=
1+Y_{k-1}(E),
\end{equation}
where we use \eqref{eq:tsystem} and \eqref{eq:y-in-t}. It is convenient to use the rapidity variable $\theta$ in \eqref{eq:e-theta-relation} and adopt the shorthand
\begin{equation}
    F^{[\pm\eta]}(\theta):=F(\theta\pm\ri \eta).
\end{equation}
The finite functional system reads
\begin{align}
\label{eq:yy-system}
Y_s^{[-\frac{\pi}{2}]}Y_s^{[+\frac{\pi}{2}]}
&=
(1+Y_{s-1})(1+Y_{s+1}),
&&s=1,\ldots,k-2,
\\
\label{eq:yb-system}
Y_{k-1}^{[-\frac{\pi}{2}]}Y_{k-1}^{[+\frac{\pi}{2}]}
&=
(1+Y_{k-2})(1+b_k)(1+\widehat b_k),
\\
\label{eq:by-system}
b_k^{[-\frac{\pi}{2}]}\widehat b_k^{[+\frac{\pi}{2}]}
&=
1+Y_{k-1},
\end{align}
Thus, the infinite $Y$-system generated by the Stokes sector of the ODE closes after introducing the two auxiliary functions $b_k$ and $\widehat{b}_k$. For $k=2$, one has $T_0=1$ and $Y_1=T_2$. The functional system reduces to
\begin{equation}
    \begin{aligned}
        Y_{1}^{[-\frac{\pi}{2}]}Y_{1}^{[+\frac{\pi}{2}]}&=(1+b_2)(1+\widehat b_2),\\
         b_2^{[-\frac{\pi}{2}]}\widehat b_2^{[+\frac{\pi}{2}]}&=1+Y_{1}.
    \end{aligned}
\end{equation}
The $k=1$ system contains no auxiliary $Y$-functions. The functional system therefore consists simply of 
\begin{equation}
     b_1^{[-\frac{\pi}{2}]}\widehat b_1^{[+\frac{\pi}{2}]}=1, 
\end{equation}
together with 
\begin{equation}
    T_{1}^{[-\frac{\pi}{2}]}T_{1}^{[+\frac{\pi}{2}]}=
(1+b_1)(1+\widehat b_1).
\end{equation}
Equations \eqref{eq:yy-system}-\eqref{eq:by-system} provide the finite algebraic relations of the problem, but they do not select a particular physical solution by themselves. The appropriate analytic and asymptotic properties must be specified. Incorporating these data converts the functional system into the non-linear integral equations, which can be solved numerically and used to recover the observables obtained from the chiral algebra and WKB recursion.

\section{Suzuki Equations}
\label{sec:suzuki}

In this section, we derive the non-linear integral equations satisfied by the $Y$-, $T$-, $Q$-functions from the functional relations \eqref{eq:yy-system}, \eqref{eq:yb-system}, and \eqref{eq:by-system} following \cite{Suzuki:2004zw}.

We first consider the source-free regime, in which the relevant functions are analytic and nonzero in the physical strip, and no singularity crosses the integration contour. Possible source terms generated by zeros and poles will be discussed later as the analytic continuation of the source-free Suzuki equations.

Applying the Fourier transform, and then taking  the logarithms of its inverse,  \eqref{eq:yy-system} and \eqref{eq:yb-system} yield
\begin{equation}
    \begin{aligned}
        \log Y_s=K\star\log\left(1+Y_{s-1}\right)+K\star\log\left(1+Y_{s+1}\right), \qquad s=1,\dots, k-2
    \end{aligned}
\end{equation}
and 
\begin{equation}\label{eq:yb-function}
\log Y_{k-1}=K \star L_{k-2}+K \star \log \left(1+b_k\right)+K \star \log \left(1+\widehat{b}_k\right) .
\end{equation}
Here the integral kernel $K$ is defined by
\begin{equation}\label{eq:k-kernel}
    K(\theta)=\frac{1}{2\pi\cosh\theta},
\end{equation}
and the convolution of two functions $f(\theta)$ and $g(\theta)$ is given by
\begin{equation}
    f\star g(\theta)=\int_{\mb R} f(\theta-\theta')g(\theta^\prime)\rd \theta'. 
\end{equation}
At this stage, the equations are written formally in terms of the functions defined on the real axis. When singularities of $b_k$ or $\widehat{b}_k$ approach the real axis, their convolutions must instead be evaluated on appropriately deformed contours away from the real axis. The same procedure can be applied to \eqref{eq:Tk-product-E}. In the source-free regime, one obtains
\begin{equation}\label{eq:logTk}
    \log T_k=K \star \log \left(1+b_k\right)+K \star \log \left(1+\widehat{b}_k\right).
\end{equation}
This formula reconstructs $T_k$ from the two auxiliary functions $b_k$ and $\widehat{b}_k$. More generally, zeros or poles of $T_k$ in the analyticity strip generate additional source terms. Such contributions are absent in the source-free sector but must be included after analytic continuation, which is discussed later.

The equations above follow only from the $Y$- and $T$-systems. They do not yet determine $b_k$ and $\widehat{b}_k$. A derivation of the integral equations for these two functions requires further information about the analytic structure and asymptotic properties of the spectral determinants $Q_\pm(E)$. We consider these properties in the subsequent sections. 

\subsection{Hadamard Factorization and Suzuki Equations}

We now turn to the non-trivial functional relations involving the auxiliary functions $b_k$ and $\widehat{b}_k$. Their definitions contain different ratios of the shifted $Q$-functions. To eliminate these ratios and make the non-linear integral equations into a closed form, we need further information about the analytic and asymptotic properties of the spectral determinants. The large-energy behavior of the $Q$-functions takes the form \cite{Dorey:2006an}
\begin{equation}
\log Q_{ \pm}(E) \sim \kappa_{ \pm}(-E)^{\mu}, \qquad|E| \longrightarrow \infty, \qquad \mu=\frac{k\alpha+1}{2\alpha}.
\end{equation}
Let $E_{n}^{(\pm)}$ denote the zeros of $Q_{\pm}(E)$ and set $N=\lfloor \mu\rfloor$. The Hadamard factorization theorem then gives 
\begin{equation}
Q_{ \pm}(E)=Q_{ \pm}(0) \mathrm{e}^{\mathcal{P}_{ \pm}(E)} \prod_{n=0}^\infty \mathcal{E}_N\left(\frac{E}{E_n^{( \pm)}}\right),
\end{equation}
where
\begin{equation}
    \mathcal{E}_N(z)=(1-z) \exp \left(z+\frac{z^2}{2}+\cdots+\frac{z^N}{N}\right).
\end{equation}
$\mathcal{P}_\pm(E)$ is a polynomial in $E$ of degree at most $N$, with its constant term absorbed into $Q_\pm(0)$.
For real $\alpha$ and $\ell$, the spectral determinants satisfy
\begin{equation}
Q_{ \pm}(E)=\overline{Q_{ \pm}(\bar{E})} .
\end{equation}
Consequently, the non-real zeros of each $Q_\pm$ occur in complex conjugate pairs, which implies the reality condition
\begin{equation}\label{eq:real-parameter}
\widehat{b}_k(\theta)=\overline{b_k(\bar{\theta})},
\end{equation}
for real $\alpha$ and $P$. In terms of the rapidity variable $\theta$ through $E=\re^{\theta/\mu}$, we introduce pairs of the non-real zeros $\theta_n^{(\pm)}$ by $E_n^{(\pm)}=\re^{\theta_n^{(\pm)}/\mu}$. It is useful to decompose the $Q$-function as
\begin{equation}\label{eq:qf-1}
    Q(\theta)=Q(0)Q_{\pm,{\rm P}}(\theta)Q_{\pm,{\rm sh}}(\theta),
\end{equation}
where $Q_{\pm,\mathrm{sh}}(\theta)$ has simple zeros at $\theta=\theta^{\pm}_n$, and $Q_{\pm,{\rm P}}(\theta)$ is a holomorphic factor that satisfies
\begin{equation}\label{eq:qf-2}
    \begin{aligned}
        Q_{\pm,{\rm sh}}(\theta)=&\prod_{n=0}^{\infty}\left[-2\sinh\Big(\frac{\theta-\theta_{n}^{(\pm)}}{2\mu}\Big)\right],\\
        \frac{d}{d\theta}\log Q_{\pm,{\rm P}}(\theta)=&C_{0,\pm}+\sum_{m=1}^{N}C_{m,\pm}\exp\left(\frac{m\theta}{\mu}\right).
    \end{aligned}
\end{equation}
Here, the detailed form of the coefficients $C_{n,\pm}$ is not important in our discussion. 
With these properties, the ratio of two shifted logarithmic $Q$-functions in \eqref{eq:b-E} and \eqref{eq:Tk-in-b} is related by
\begin{equation}\label{eq:logQ-relation}
    \mc F\left[\frac{\rd}{\rd \theta}\log\frac{Q_{\pm,\rm sh}\left(\theta+\frac{\ri\pi (k+2)}{2}\right)}{Q_{\pm,\rm sh}\left(\theta-\frac{\ri\pi k}{2}\right)}\right]=\left(1+\re^{-\pi q}\right)\widehat{G}(q) \mc F\left[\frac{\rd}{\rd \theta}\log\frac{Q_{\pm,\rm sh}\left(\theta+\frac{\ri\pi k}{2}\right)}{Q_{\pm,\rm sh}\left(\theta-\frac{\ri\pi k}{2}\right)}\right],
\end{equation}
where $\widehat{G}(q)$ is defined by
\begin{equation}
    \widehat{G}(q)=\mc F[G](q)=\frac{\sinh \left[\frac{\pi q (1-\alpha)}{2\alpha}\right]}{2 \cosh (\frac{\pi q}{2}) \sinh \left(\frac{\pi q}{2\alpha} \right)}.
\end{equation}
Here we have used the formula
\begin{equation}
\begin{aligned}
\mathcal{F} & {\left[\operatorname{coth}\left(\frac{\theta-\theta_n^{( \pm)} \pm \mathrm{i} c}{2 \mu}\right)\right](q) } =-2 \pi \mathrm{i} \mu \exp\left(-\mathrm{i} q \theta_n^{( \pm)}\right) \frac{\exp [ \pm q(\pi \mu-c)]}{\sinh (\pi \mu q)}.
\end{aligned}
\end{equation}
We have also used the conventions for the Fourier transform as
\begin{equation}
\widehat{f}(q)=\mc F[f](q)=\int_{\mathbb{R}} \mathrm{e}^{-\mathrm{i} q \theta} f(\theta) \mathrm{d} \theta, \qquad f(\theta)=\int_{\mathbb{R}} \frac{\mathrm{d} q}{2 \pi} \mathrm{e}^{\mathrm{i} q \theta} \widehat{f}(q).
\end{equation}
Taking the inverse Fourier transform and integrating  \eqref{eq:logQ-relation} with respect to $\theta$, we obtain
\begin{equation}
    \log\frac{Q_{\pm,\rm sh}\left(\theta+\frac{\ri\pi (k+2)}{2}\right)}{Q_{\pm,\rm sh}\left(\theta-\frac{\ri\pi k}{2}\right)}=\mc F^{-1}\left[\left(1+\re^{-\pi q}\right)\widehat{G}(q) \right]\star\log\frac{Q_{\pm,\rm sh}\left(\theta+\frac{\ri\pi k}{2}\right)}{Q_{\pm,\rm sh}\left(\theta-\frac{\ri\pi k}{2}\right)}+\mc G_k,
\end{equation}
where $\mc G_k$ are constants which come from the zero-modes of $\left(1+\re^{-\pi q}\right)\widehat{G}(q)$. Furthermore, we  find that contributions from $ \log Q_{\pm,\rm P}(\theta)$ in \eqref{eq:qf-2} vanish identically under this process. Therefore, we conclude
\begin{equation}
      \log\frac{Q_{\pm}\left(\theta+\frac{\ri\pi (k+2)}{2}\right)}{Q_{\pm}\left(\theta-\frac{\ri\pi k}{2}\right)}=\mc F^{-1}\left[\left(1+\re^{-\pi q}\right)\widehat{G}(q) \right]\star\log\frac{Q_{\pm}\left(\theta+\frac{\ri\pi k}{2}\right)}{Q_{\pm}\left(\theta-\frac{\ri\pi k}{2}\right)}+\mc G_k.
\end{equation}
This relation together with \eqref{eq:b-E}, \eqref{eq:bhat-E}, \eqref{eq:Tk-in-bhat} and \eqref{eq:Tk-in-b}
leads to 
\begin{equation}
\begin{aligned}
    \log b_k(\theta)&=d_b(\theta)+\log \omega^{\mp(k+1)\left(\ell+\frac{1}{2}\right)}\\
    &+K \star\log\left(1+Y_{k-1}\right)+G \star \log \left(1+b_k\right)-\mc F^{-1}\left[\re^{-\pi q}\widehat{G}(q)\right] \star \log \left(1+\widehat{b}_k\right),
\end{aligned}
\end{equation}
where $d_b$ contains the zero modes, which will be determined later. Similarly, one can derive the expression for $\widehat{b}_k$ as
\begin{equation}
\begin{aligned}
    \log \widehat{b}_k(\theta)&=d_{\widehat{b}}(\theta)+\log \omega^{\pm(k+1)\left(\ell+\frac{1}{2}\right)}\\
    &+K \star\log\left(1+Y_{k-1}\right)+G \star \log \left(1+\widehat{b}_k\right)-\mc F^{-1}\left[\re^{\pi q}\widehat{G}(q)\right] \star \log \left(1+b_k\right).
\end{aligned}
\end{equation}
The logarithms $\log(1+b_k)$ and $\log(1+\widehat b_k)$ may develop singularities on the real $\theta$-axis. We therefore adopt an $\ri\delta$-prescription in which the integration contour associated with $b_k$ is displaced to $\mathbb{R}-\mathrm{i}\delta$, while that associated with $\widehat b_k$ is displaced to $\mathbb{R}+\mathrm{i}\delta$. These opposite deformations are compatible with the reality condition and keep the convolutions well-defined, provided that $\delta$ is in the region
\begin{equation}\label{eq:delta-condition}
    \max\left\{0,\frac{\pi(\alpha-1)}{2\alpha}\right\}
    <\delta<\frac{\pi}{2}.
\end{equation}
Then the resulting non-linear integral equations (NLIEs) can be written in a compact form as follows:
\begin{equation}\label{eq:source-free-suzuki}
    \begin{aligned}
        \log Y_s
&=
K\star L_{s-1}
+
K\star L_{s+1},
\qquad
s=1,\dots,k-2,\\
\log Y_{k-1}
&=
K\star L_{k-2}
+
K^{[+\delta]}\star B^-
+
K^{[-\delta]}\star\widehat{B}^{+},\\
\log b_k^-
&=
d_b^{-}-\ri\pi\nu
+K^{[-\delta]}\star L_{k-1}+G\star B^-
-\mc F^{-1}\left[\re^{-(\pi-2\delta) q}\widehat{G}(q)\right]\star\widehat{ B}^{+},\\
\log \widehat b_k^+
&=
d_{\widehat{b}}^{+}+\ri\pi\nu
+K^{[+\delta]}\star L_{k-1}+G\star\widehat{ B}^{+}
-\mc F^{-1}\left[\re^{(\pi-2\delta) q}\widehat{G}(q)\right]\star B^-.
    \end{aligned}
\end{equation}
Here, we define
\begin{equation}
    L_s(\theta)=\log\left(1+Y_s(\theta)\right), \quad B^-(\theta)=\log\left(1+b_k(\theta-\ri\delta)\right), \quad \widehat{B}^+(\theta)=\log\left(1+\widehat{b}_k(\theta+\ri\delta)\right).
\end{equation}
With the assumption \eqref{eq:delta-condition}, the two inverse Fourier transforms to the rapidity variable $\theta$ in the last two equations can be written directly as $G\left(\theta+\ri(\pi-2\delta)\right)$ and $G\left(\theta-\ri(\pi-2\delta)\right)$, respectively. For $k=2$, the first equation is absent. For $k=1$, there are no $Y$-nodes, so $L_0=0$, and only the two equations for $b_1^-$ and $\widehat{b}_1^+$ remain.

A finite, closed NLIE system of this type was developed by
J.~Suzuki for spin-$\frac{k}{2}$ quantum chains \cite{Suzuki:1998ve, Suzuki:2004zw}. We therefore refer to these equations as Suzuki equations. Closely related systems were subsequently
adapted to the fractional supersymmetric sine-Gordon theories \cite{Dunning:2002tt},
including the $\mathcal N=1$ supersymmetric sine-Gordon model \cite{Bajnok:2003dk, Hegedus:2006st}. 

The driving terms $d_b(\theta)$ and $d_{\widehat{b}}(\theta)$ in \eqref{eq:source-free-suzuki} can be determined by the asymptotic behavior of the $Q$-functions. We fix them to be
\begin{equation}\label{eq:free-source-terms}
    d_b(\theta)=-m_{\rm eff}\re^\theta,\qquad d_{\widehat{b}}(\theta)=-m_{\rm eff}\re^\theta.
\end{equation}
Here the effective mass $m_{\rm eff}$, which depends on the level $k$ and coupling $\beta$, fixes the normalization of the Suzuki equations. Its general expression is given by \eqref{eq:mass-formula}. The Suzuki equations with these driving terms are indeed the conformal limit, or the kink limit, of the integral equations in \cite{Suzuki:1998ve, Dunning:2002tt, Bajnok:2003dk}. 

The special values of the parameters noted in footnote \ref{ft:footnote} occur for odd $k$ when $\mu=\frac{k\alpha+1}{2\alpha}$ is a positive integer. Although the asymptotic solutions used there do not apply at these special values, the Suzuki equations and the quantum WKB periods remain regular at these discrete parameters. We can therefore use the above integral equations directly there. Our numerical checks confirm that they are still valid at the special values tested.

Closed-form solutions of these coupled non-linear integral equations are generally unavailable, and they are usually solved numerically by iteration. An important exception occurs for $k=1$ at the free-fermion point $\beta^2=1/2$. In this case, $\alpha=1$, and the self-interaction kernel $G(\theta)$ vanishes identically. Consequently, the two auxiliary functions decouple:
\begin{equation}
\log b_1(\theta)=-m_{\rm {eff }} e^\theta-\mathrm{i} \pi \nu, \qquad  \log \widehat{b}_1(\theta)=-m_{\rm {eff }} e^\theta+\mathrm{i} \pi \nu .
\end{equation}
The corresponding $T_1(\theta)$ is reconstructed from
\begin{equation}
\log T_1(\theta)=K^{[+\delta]} \star B_1^{-}+K^{[-\delta]} \star \widehat{B}_1^{+}.
\end{equation}
At the free-fermion point, these convolutions can be evaluated explicitly,
\begin{equation}
\begin{aligned}
\log T_1(\theta)= & -\log \Gamma\left(\frac{X}{2 \pi}+\frac{1}{2}+\frac{P}{\sqrt{2}}\right)-\log \Gamma\left(\frac{X}{2 \pi}+\frac{1}{2}-\frac{P}{\sqrt{2}}\right) +\frac{X}{\pi} \log \left(\frac{X}{2 \pi}\right)-\frac{X}{\pi}+\log (2 \pi),
\end{aligned}
\end{equation}
providing
\begin{equation}
    X=m_{\rm eff}\re^\theta, \qquad \hbar=\re^{-\theta}.
\end{equation}
Here we set the effective mass parameter $m_{\rm eff}=\pi/2$ as given by the general formula \eqref{eq:mass-formula}.
This expression for $\log T_1(\theta)$ coincides with the Borel-resummed quantum period \eqref{eq:free-fermion-resummation} at the free-fermion point obtained previously. We thus conclude
\begin{equation}
\log T_1(\theta)=\frac{1}{\hbar} s_0 \Pi_{\mathcal{C}}(\hbar)
\end{equation}
for the free-fermion point.
Numerical comparison of the Borel–Pad{\'e} resummation with the solutions of the Suzuki equations provides strong evidence that the same relation holds at $k=1$ for generic $\beta$.

For higher $k$, the phase of the leading Borel singularity depends on $k$. With the conventions used here,
\begin{equation}
    A_1=\re^{\ri k\pi/2}m_{\rm eff}.
\end{equation}
For even $k$, in particular,  the Borel–Pad{\'e} singularities appear on the real axis; see Figure \ref{fig:borel-pade}. Therefore, the quantum WKB periods are not Borel summable along real positive $\hbar$. Introduce the rephased WKB series
\begin{equation}
    \widetilde{\Pi}_{\mc C}(\hbar)=\re^{-\ri\phi_k}\Pi_{\mc C}\left(\re^{\ri\phi_k}\hbar\right),\qquad \phi_k=\frac{\pi}{2}(k-1);
\end{equation}
its leading Borel singularities are then moved to $\zeta=\pm\ri m_{\rm eff}$. At the orders examined numerically, no Borel–Pad{\'e} singularity lies on the positive real axis after this rephasing. The numerical data support the relation
\begin{equation}
\log T_k\left(\theta\right)=\frac{1}{\hbar}s_0 \widetilde{\Pi}_{\mc C}\left(\hbar\right), \qquad \hbar=\re^{-\theta}.
\end{equation}
We verify this relation between the Borel resummation of the WKB series and the solutions of the Suzuki equations numerically and find good agreement, but an analytic proof of this relation remains an open problem.

The exact free-fermion solution and the numerical comparisons at generic parameters indicate that the Suzuki equations provide a non-perturbative realization of the quantum WKB periods. We now test this identification at the level of ultraviolet observables. The effective central charge probes the plateau structure of the NLIEs, while the large-$\theta$ expansion of $\log T_k(\theta)$ recovers the hierarchy of local integrals of motion.

\subsection{Effective Central Charge and Integrals of Motion}

\subsubsection{Effective Central Charge}

The effective central charge provides an independent test of the Suzuki equations. In the source-free regime, with the contours displaced according to the $\ri\delta$ prescription, it is given by
\begin{equation}
c_{\mathrm{eff}}=\frac{6m_{\rm eff}}{\pi^2}\int_{\mb R}  \left[ \re^{\theta-\ri\delta} B^{-}(\theta)+ \re^{\theta+\ri\delta}\widehat{B}^{+}(\theta)\right]\rd \theta.
\end{equation}
As long as no zero or singularity crosses either displaced contour, this expression is independent of $\delta$. No reality condition on $P$ is required in the derivation below; $P$, and hence the plateau parameter introduced later, may be complex.

The above integral representation can be evaluated exactly by the standard dilogarithm method. We introduce the Rogers dilogarithm function by
\begin{equation}
  \mathcal L(z)
  =
  -\frac{1}{2}
  \int_0^z
  \left[
    \frac{\log y}{1-y}
    +
    \frac{\log(1-y)}{y}
  \right]\mathrm{d}y.
  \label{eq:Rogers-definition}
\end{equation}
For convenience, we define
\begin{equation}
  \mathcal B(\theta)=1+b_k(\theta),
  \qquad
  \widehat{\mathcal B}(\theta)=1+\widehat b_k(\theta),
  \label{eq:Boltzmann-factors}
\end{equation}
so that,
\begin{equation}
  B^-=\log\mathcal B^-,
  \qquad
  \widehat B^+=\log\widehat{\mathcal B}^+.
\end{equation}
The solutions of the Suzuki equations have constant plateaux near the boundaries $\theta\to\pm\infty$. For the left and right limits, we label the constant values by the subscripts $A=\mathrm{L}$ and $\mathrm{R}$, respectively. We then define $\mathscr F_A$ by
\begin{equation}
  \mathscr F_A
  =
  \mathcal L\left((\mathcal B^A)^{-1}\right)
  +
  \mathcal L\left((\widehat{\mathcal B}^A)^{-1}\right)
  +
  \sum_{s=1}^{k-1}
  \mathcal L\left((1+Y_s^A)^{-1}\right).
  \label{eq:F-plateau}
\end{equation}
The effective central charge can then be written as
\begin{equation}
  c_{\mathrm{eff}}
  =
  \frac{6}{\pi^2}
  \left(
    \mathscr F_{\mathrm{R}}-\mathscr F_{\mathrm{L}}
  \right)
  -
  \frac{3\mathrm{i}\nu}{\pi}
  \left[
    \log\mathcal B^{\mathrm{L}}
    -
    \log\widehat{\mathcal B}^{\mathrm{L}}
  \right].
  \label{eq:ceff-dilog-general}
\end{equation}
The second term comes from the contribution of the twist $\mp\ri\pi\nu$ in the Suzuki equations. We will evaluate $c_{\rm eff}$  by solving the constant version of the Suzuki equations. On the left plateau, the driving terms vanish. The zero modes of the two kernels are
\begin{equation}
  \int_{\mathbb R}K(\theta)\,\mathrm{d}\theta
  =
  \frac{1}{2},
  \qquad
  \int_{\mathbb R}G(\theta)\,\mathrm{d}\theta
  =
  \frac{1-\alpha}{2}.
  \label{eq:kernel-zero-modes}
\end{equation}
The constant Suzuki equations therefore reduce to a set of algebraic equations
\begin{align}
  \log Y_s^{\mathrm{L}}
  &=
  \frac{1}{2}\log(1+Y_{s-1}^{\mathrm{L}})
  +
  \frac{1}{2}\log(1+Y_{s+1}^{\mathrm{L}}),
  \qquad
  s=1,\ldots,k-2,\\
  \log Y_{k-1}^{\mathrm{L}}
  &=
  \frac{1}{2}\log(1+Y_{k-2}^{\mathrm{L}})
  +
  \frac{1}{2}\log\mathcal B^{\mathrm{L}}
  +
  \frac{1}{2}\log\widehat{\mathcal B}^{\mathrm{L}},\\
  \log b_k^{\mathrm{L}}
  &=
  -\mathrm{i}\pi\nu
  +\frac{1}{2}\log(1+Y_{k-1}^{\mathrm{L}})
  +\frac{1-\alpha}{2}
  \left(
    \log\mathcal B^{\mathrm{L}}
    -
    \log\widehat{\mathcal B}^{\mathrm{L}}
  \right),\\
  \log\widehat b_k^{\mathrm{L}}
  &=
  +\mathrm{i}\pi\nu
  +\frac{1}{2}\log(1+Y_{k-1}^{\mathrm{L}})
  +\frac{1-\alpha}{2}
  \left(
    \log\widehat{\mathcal B}^{\mathrm{L}}
    -
    \log\mathcal B^{\mathrm{L}}
  \right).
\end{align}
Introduce the parameter $p=\pi\beta^2\nu=\pi\beta\sqrt{k}P$. The solutions of the plateau equations are 
\begin{align}
  1+Y_s^{\mathrm{L}}
  &=
  \left[
    \frac{\sin((s+1)p)}{\sin p}
  \right]^2,
  \qquad
  s=1,\ldots,k-1,\\
  \mathcal B^{\mathrm{L}}
  &=
  \frac{\sin((k+1)p)}{\sin p}
  e^{-\mathrm{i}kp},
  &
  \widehat{\mathcal B}^{\mathrm{L}}
  &=
  \frac{\sin((k+1)p)}{\sin p}
  e^{+\mathrm{i}kp},\\
  b_k^{\mathrm{L}}
  &=
  \frac{\sin(kp)}{\sin p}
  e^{-\mathrm{i}(k+1)p},
  &
  \widehat b_k^{\mathrm{L}}
  &=
  \frac{\sin(kp)}{\sin p}
  e^{+\mathrm{i}(k+1)p}.
  \label{eq:left-plateau}
\end{align}
These expressions are analytic functions of the complex variable $p$, away from their apparent singularities, where the solutions are understood by analytic continuation. The logarithmic branches are chosen continuously from $p=0$. On the right plateau, we have
\begin{equation}
  \mathcal B^{\mathrm{R}}
  =
  \widehat{\mathcal B}^{\mathrm{R}}
  =
  1,
  \qquad
  1+Y_s^{\mathrm{R}}
  =
  \left[
    \frac{
      \sin\left(\frac{(s+1)\pi}{k+2}\right)
    }{
      \sin\left(\frac{\pi}{k+2}\right)
    }
  \right]^2.
  \label{eq:right-plateau}
\end{equation}
Thus, the $Y_s^{\rm R}$ do not generally vanish, even though the two auxiliary functions do. The dilogarithm identity gives
\begin{equation}
  \mathscr F_{\mathrm{R}}
  =
  2\mathcal L(1)
  +
  \sum_{s=1}^{k-1}
  \mathcal L\left(
    \frac{
      \sin^2\left(\frac{\pi}{k+2}\right)
    }{
      \sin^2\left(\frac{(s+1)\pi}{k+2}\right)
    }
  \right)=
  \frac{\pi^2}{3}
  +
  \frac{\pi^2}{3}\frac{k-1}{k+2}.
  \label{eq:F-right}
\end{equation}
The corresponding identity for the left plateau is
\begin{equation}
  \mathscr F_{\mathrm{L}}
  =
  \mathcal L\left((\mathcal B^{\mathrm{L}})^{-1}\right)
  +
  \mathcal L\left(
    (\widehat{\mathcal B}^{\mathrm{L}})^{-1}
  \right)
  +
  \sum_{s=1}^{k-1}
  \mathcal L\left((1+Y_s^{\mathrm{L}})^{-1}\right)
  =
  \frac{\pi^2}{6}.
  \label{eq:F-left}
\end{equation}
From the left-plateau solution,
\begin{equation}
  \log\mathcal B^{\mathrm{L}}
  -
  \log\widehat{\mathcal B}^{\mathrm{L}}
  =
  -2\mathrm{i}kp.
\end{equation}
Combining the two plateau contributions with the twist term from \eqref{eq:left-plateau} yields
\begin{equation}
  c_{\mathrm{eff}}(P)=
  \frac{3k}{k+2}-6k\beta^2\nu^2=\frac{3k}{k+2}-6k^2P^2.
  \label{eq:ceff-final}
\end{equation}
This expression agrees with \cite[Eq.~(23)]{Dunning:2002tt}. Finally, the effective central charge is directly related to the first local integral of motion:
\begin{equation}
     c_{\mathrm{eff}}(P)=-6k^2 I_1(P).
\end{equation}

Thus, the plateau analysis reproduces the first member of the hierarchy, $I_1(P)$, independently of the WKB calculation. We now extend this comparison to the higher local integrals of motion by studying the large-rapidity expansion of $\log T_k$.

\subsubsection{Integrals of Motion}

Expanding the kernel in the representation \eqref{eq:k-kernel}, we write the large-$\theta$ behavior of $\log T_k$ in \eqref{eq:logTk} as
\begin{equation}\label{eq:t-expansion}
\log T_{k}(\theta)
\sim
\sum_{n=1}^\infty J_{2n-1} \re^{-(2n-1)\theta}, \qquad \theta\to+\infty.
\end{equation}
The expansion coefficients are given by
\begin{equation}\label{eq:t-expansion-coef}
J_{2n-1}=\frac{(-1)^{n-1}}{\pi}
\int_{\mb R} \re^{(2n-1)\theta}
\Big[
\re^{-\ri(2n-1)\delta}B^{-}(\theta)
+\re^{\ri (2n-1)\delta}\widehat{B}^+(\theta)
\Big]
\rd\theta.
\end{equation}
As long as no singularity crosses either displaced contour, these coefficients are independent of $\delta$. For real $P$, the expression reduces to
\begin{equation}
    J_{2n-1}=\frac{2(-1)^{n-1}}{\pi}
\rm Re\Big[\int_{\mb R} \re^{(2n-1)(\theta-\ri\delta)}
B^{-}(\theta)
\rd\theta\Big].
\end{equation}
These expansion coefficients $J_{2n-1}$ are proportional to the local integrals of motion $I_{2n-1}(P)$
\begin{equation}
    J_{2n-1}=C_{2n-1}I_{2n-1}(P).
\end{equation}
The normalization constants $C_{2n-1}$ depend on the level $k$ and the coupling $\beta$. To fix the normalization of the driving term, we define the effective mass parameter in the Suzuki equations as the amplitude of the classical WKB period, 
\begin{equation}\label{eq:mass-period}
\Pi_{\gamma_b}^{(0)}=2\int_{0}^{1}(x^{2\alpha}-1)^{k/2}\,\rd x=2\re^{\ri\pi k/2}\int_{0}^{1}(1-x^{2\alpha})^{k/2}\,\rd x.
\end{equation}
It can be represented in terms of the Euler Beta or Gamma functions as
\begin{equation}
    \Pi_{\gamma_b}^{(0)}=\re^{\ri\pi k/2}
\frac{1}{\alpha} B\left(\frac{1}{2 \alpha}, 1+\frac{k}{2}\right)=\re^{\ri\pi k/2}\frac{1}{\alpha} \frac{\Gamma\left(\frac{1}{2 \alpha}\right) \Gamma\left(1+\frac{k}{2}\right)}{\Gamma\left(1+\frac{k}{2}+\frac{1}{2 \alpha}\right)}.
\end{equation}
Therefore
\begin{equation}
\label{eq:mass-formula}
    m_{\rm eff}=\left|\Pi_{\gamma_b}^{(0)}\right|=\frac{1}{\alpha}\frac{\Gamma\left(\frac{1}{2 \alpha}\right) \Gamma\left(1+\frac{k}{2}\right)}{\Gamma\left(1+\frac{k}{2}+\frac{1}{2 \alpha}\right)}.
\end{equation}
Since $\hbar=\re^{-\theta}$, the large-$\theta$ expansion of $\log T_k$ is directly comparable with the WKB expansion. The ODE/IM correspondence identifies the asymptotic expansions of $\log T_k$ \eqref{eq:t-expansion} with the WKB expansions \eqref{eq:pi-expansion} associated with the contour $\mc C$ as in Figure \ref{fig:Pochhammer-contour}, specifically
\begin{equation}\label{eq:wkb-expansion-coef}
    J_{2n-1}=\ri^{(k-1)(2n-1)}\Pi_{\mc C}^{(n)}=\ri^{(k-1)(2n-1)}\binom{\frac{1}{2}}{n} \frac{k^n}{\beta^{2 n}} \mc J_{\mc C}^{-\frac{(2 n-1) k}{2},-2 n} I_{2n-1},
\end{equation}
where $\mc J_{\mc C}^{a,b}$ is defined as \eqref{eq:contour-integral}. The phase factor originates from the rotation $\hbar\to \re^{\ri\phi_k}\hbar$ introduced earlier.

\begin{table}[t]
\centering
\setlength{\tabcolsep}{7pt}
\renewcommand{\arraystretch}{1.08}
\sisetup{
  detect-all,
  group-digits=false
}
\begin{tabular}{ccccc}
\toprule
$k$ & $P$ & $n$
& {$J_{2n-1}^{\mathrm{WKB}}$}
& {$J_{2n-1}^{\mathrm{NLIE}}$}
\\
\midrule

\multirow{3}{*}{$1$}
& \multirow{3}{*}{\num{0.400}}
& 1 &  0.013333333333333 &  0.013333333333333 \\
&& 2 &  0.047288888888889 &  0.047288888888887 \\
&& 3 & -0.30354935873016  & -0.30354935873015  \\
\addlinespace

\multirow{3}{*}{$2$}
& \multirow{3}{*}{\num{0.200}}
& 1 &  0.28274333882308 &  0.28274333882332 \\
&& 2 & -0.59376101152847 & -0.59376101152905 \\
&& 3 &  7.1667696292751  &  7.166769629281   \\
\addlinespace

\multirow{3}{*}{$3$}
& \multirow{3}{*}{\num{0.120}}
& 1 &   0.9088          &   0.90880000000005 \\
&& 2 &  -6.2754353323405 &  -6.2754353323406  \\
&& 3 & 227.13346777553   & 227.13346777553    \\
\addlinespace

\multirow{3}{*}{$4$}
& \multirow{3}{*}{\num{0.080}}
& 1 &    2.176495390407  &    2.1764953904072 \\
&& 2 &  -48.796953265321  &  -48.796953265324  \\
&& 3 & 5564.3834804051    & 5564.3834804054    \\
\addlinespace

\multirow{3}{*}{$5$}
& \multirow{3}{*}{\num{0.060}}
& 1 &      4.5592380952381 &      4.559238095245  \\
&& 2 &   -341.46547126202    &   -341.46547126238   \\
&& 3 & 128167.91714033        & 128167.91714043       \\
\addlinespace

\multirow{3}{*}{$6$}
& \multirow{3}{*}{\num{0.050}}
& 1 &       8.9535390627309 &       8.9535390627548 \\
&& 2 &   -2294.9821281335     &   -2294.9821281382    \\
&& 3 & 2925516.0792112         & 2925516.0792164        \\

\bottomrule
\end{tabular}
\caption{Comparison of the asymptotic expansion \eqref{eq:t-expansion-coef} from the source-free Suzuki equations with the WKB expansion \eqref{eq:wkb-expansion-coef} at $\beta^2=1/2$. The parameter $P$ is chosen below the first critical value for $k=1,\dots,6$, so that there are no additional source terms. The displayed values correspond to $J_{2n-1}$ for $n=1,2,3$.
}
\label{tab:source-free-comparison}
\end{table}
We tested this relation numerically by solving the source-free Suzuki equations and evaluating the coefficients $J_{2n-1}$ for various values of $k$, $\beta$, and $P$. Table \ref{tab:source-free-comparison} displays representative results at $\beta^2=1/2$, with $P$ chosen below the first critical value for each $k$, so that there are no additional source terms. The agreement confirms both the normalization and the phase relating $T_k(\theta)$ to the quantum WKB period $\Pi_{\mc C}(\hbar)$. These values also agree with the first integrals of motion obtained directly from the algebra of the underlying conformal field theory.

The comparison above assumes the source-free analyticity domain and therefore applies only below the first critical value of $P$. To determine whether the relation persists beyond this domain, we must follow the zeros that cross the displaced contours and include the corresponding residue contributions. This leads to the analytically continued Suzuki equations.

\subsection{Analytic Continuation}

The source-free Suzuki equations \eqref{eq:source-free-suzuki} with the driving terms \eqref{eq:free-source-terms} rely on the analyticity assumptions used when shifting the integration contours. As the momentum $P$ is varied, zeros of the relevant $T$-functions may cross these contours, invalidating the original assumptions. To remain on the same analytic branch, one may either deform the contours continuously or restore them to their prescribed branches and include the corresponding residue contributions. A simple zero corresponds to a pole in the convolution; each contour crossing generates a source term given by a primitive of the relevant kernel. The resulting equations are the analytically continued, or excited-state, Suzuki equations; see \cite{Suzuki:2004zw, Hegedus:2006st} for details.

It is convenient to introduce the dimensionless momentum $p=\pi\beta\sqrt{k}P$.  The left plateau values are
\begin{equation}\label{eq:ac-plateaux}
\begin{aligned}
T_s^{\mathrm L}
 &=\frac{\sin((s+1)p)}{\sin p},
 &&1\leq s\leq k,\\
Y_s^{\mathrm L}
 &=T_{s-1}^{\mathrm L}T_{s+1}^{\mathrm L},
 &1+Y_s^{\mathrm L}&=(T_s^{\mathrm L})^2,
 \qquad 1\leq s<k,\\
1+b_k^{\mathrm L}
 &=\re^{-\ri kp}T_k^{\mathrm L},
 &b_k^{\mathrm L}&=\re^{-\ri(k+1)p}T_{k-1}^{\mathrm L}.
\end{aligned}
\end{equation}
The plateau values $T_s^{\rm L}$ vanish at
\begin{equation}\label{eq:ac-plateau-critical}
P_{s,n}=\frac{n}{(s+1)\beta\sqrt{k}},
\qquad 1\leq s\leq k,
\qquad n\in\mathbb Z\setminus (s+1)\mathbb Z.
\end{equation}
The excluded values correspond to removable singularities of the ratio of sine functions. These values provide the candidate critical points at which a zero of $T_s$ can enter from the left end of the integration contour. They need not exhaust all possible critical points, since other singularities may cross the contour at finite rapidity. The first two positive critical points are 
\begin{equation}\label{eq:ac-first-thresholds}
P_{k,1}=\frac{1}{(k+1)\beta\sqrt{k}},
\qquad
P_{k-1,1}=\frac{1}{k\beta\sqrt{k}},
\end{equation}
associated with $T_k$ and $T_{k-1}$, respectively.

We define primitives of the kernels by
\begin{equation}
    K(\theta)=\frac{1}{2\pi\ri}\frac{\rd}{\rd \theta}\log S_K(\theta),\qquad G(\theta)=\frac{1}{2\pi\ri}\frac{\rd}{\rd \theta}\log S_G(\theta).
\end{equation}
Their branches and integration constants are fixed by
\begin{equation}
\begin{aligned}
    \log S_K(\theta)&=2\pi\ri\int_0^\theta K(\theta^\prime)\rd\theta^\prime-\frac{\ri\pi}{2},\\
    \log S_G(\theta)&=2\pi\ri\int_0^\theta G(\theta^\prime)\rd\theta^\prime-\frac{\ri\pi}{2}(1-\alpha),
\end{aligned}
\end{equation}
so that
\begin{equation}
\begin{aligned}
    \log S_K(-\infty)=-\ri\pi,& \qquad \log S_K(+\infty)=0,\\
    \log S_G(-\infty)=-\ri\pi(1-\alpha),& \qquad\log S_G(+\infty)=0.
\end{aligned}
\end{equation}
These integration constants follow from
\begin{equation}
    \int_{\mb R}K(\theta)\rd\theta=\frac{1}{2}, \qquad \int_{\mb R}G(\theta)\rd\theta=\widehat{G}(0)=\frac{1-\alpha}{2}.
\end{equation}
Consider a continuation sector in which the required contour corrections are generated by a finite collection of simple zeros of the $T$-functions, with no additional singularities crossing the contours. Let $h_{s,a}$ denote the zeros of $T_s$ in this sector, and define 
\begin{equation}\label{eq:ac-D-sources}
\begin{aligned}
\theta^*_{s,a}&=h_{s,a}-\frac{\ri\pi}{2},\qquad 1\leq s\leq k,\\
D_s(\theta)
 &=\sum_a
   \log S_K(\theta-\theta^*_{s,a}-\ri0),
 \qquad D_0=0.
\end{aligned}
\end{equation}
The infinitesimal prescription specifies the branch reached by analytic continuation from the source-free solution. Restoring the residue corrections encoded in $D_s$, the reconstructed $T$-functions become
\begin{equation}\label{eq:ac-T-correction}
\begin{aligned}
\log T_s&=D_s+K\star L_s,\qquad 1\leq s<k,\\
\log T_k&=D_k+K^{[+\delta]}\star B^- +K^{[-\delta]}\star\widehat B^+.
\end{aligned}
\end{equation}
Using $Y_s=T_{s-1}T_{s+1}$, we obtain
\begin{equation}\label{eq:ac-logY}
\begin{aligned}
\log Y_s={}&D_{s-1}+D_{s+1}
 +K\star L_{s-1}+K\star L_{s+1},\qquad 1\leq s\leq k-2,\\
\log Y_{k-1}={}&D_{k-2}+D_k+K\star L_{k-2}+K^{[+\delta]}\star B^-
  +K^{[-\delta]}\star\widehat B^+.
\end{aligned}
\end{equation}
Thus, a zero of $T_s$ contributes directly only to the equations associated with its neighboring $Y$-nodes. The corresponding source terms in the $b$-functions are
\begin{equation}\label{eq:ac-b-sources}
\begin{aligned}
\mathfrak D_k^-(\theta)={}&
 \sum_a
 \log S_G(\theta-\theta^*_{k,a}-\ri\delta)+\sum_a
       \log S_K(\theta-\theta^*_{k-1,a}-\ri\delta),\\
\widehat{\mathfrak D}_k^+(\theta)={}&
 -\sum_a
       \log S_G(\theta-\theta^*_{k,a}-\ri\pi+\ri\delta)-\sum_a
       \log S_K(\theta-\theta^*_{k-1,a}-\ri\pi+\ri\delta).
\end{aligned}
\end{equation}
The sourced $b$-equations therefore read
\begin{equation}\label{eq:ac-b-equations}
\begin{aligned}
\log b_k^-={}&d_b^--\ri\pi\nu+\mathfrak D_k^-
 +K^{[-\delta]}\star L_{k-1}+G\star B^- -\mc F^{-1}\!\left[
 \re^{-(\pi-2\delta)q}\widehat G(q)
 \right]\star\widehat B^+,\\
\log\widehat b_k^+={}&d_{\widehat b}^++\ri\pi\nu
 +\widehat{\mathfrak D}_k^+
 +K^{[+\delta]}\star L_{k-1}+G\star\widehat B^+ -\mc F^{-1}\!\left[
 \re^{(\pi-2\delta)q}\widehat G(q)
 \right]\star B^-.
\end{aligned}
\end{equation}
The exponential driving term remains unchanged. These equations \eqref{eq:ac-logY}-\eqref{eq:ac-b-equations} are valid only within the continuation sector under consideration. If further zeros or poles cross the contours, their residue contributions must be added separately.

The hole positions are determined self-consistently by quantization conditions. For a simple zero $h_{s,a}$ of $T_k$, the $T$-$Q$ relation \eqref{eq:Tk-in-b} implies
\begin{equation}\label{eq:ac-top-quantization}
1+b_k(\theta^*_{k,a})=0,
\qquad
\log b_k^-(\theta^*_{k,a}+\ri\delta)
 =2\pi\ri I_{k,a},
\quad I_{k,a}\in\mathbb Z+\frac12,
\end{equation}
provided that the remaining factors in the relation are finite and nonzero. For a zero of $T_s$ with $s<k$, the $T$-system gives
\begin{equation}\label{eq:ac-lower-quantization}
1+Y_s(\theta^*_{s,a})=0,
\qquad
\log Y_s(\theta^*_{s,a})=2\pi\ri I_{s,a},
\quad I_{s,a}\in\mathbb Z+\frac12,
\quad 1\leq s<k.
\end{equation}
The appropriate half-integer quantum numbers and logarithmic sheets are fixed by continuously tracking the zeros from the source-free solution. 

The $T_k$-holes also contribute explicitly to the large-$\theta$ expansion of $\log T_k$. The coefficients become 
\begin{equation}
\begin{aligned}
J_{2n-1}={}&\frac{(-1)^{n-1}}{\pi}
 \int_{\mathbb R}\re^{(2n-1)\theta'}
 \Big[
 \re^{-\ri(2n-1)\delta}B^-(\theta')
 +\re^{\ri(2n-1)\delta}\widehat B^+(\theta')
 \Big]\,\rd\theta'\\
 &-\frac{2}{2n-1}
   \sum_a\re^{(2n-1)h_{k,a}}.
\end{aligned}
\label{eq:ac-asymptotic-coefficients}
\end{equation}
Only zeros of $T_k$ contribute explicit residue terms to the expansion of $\log T_k$; lower-node holes affect these coefficients indirectly through the coupled integral equations. 

\begin{figure}[h]
    \centering
    \includegraphics[width=0.95\linewidth]{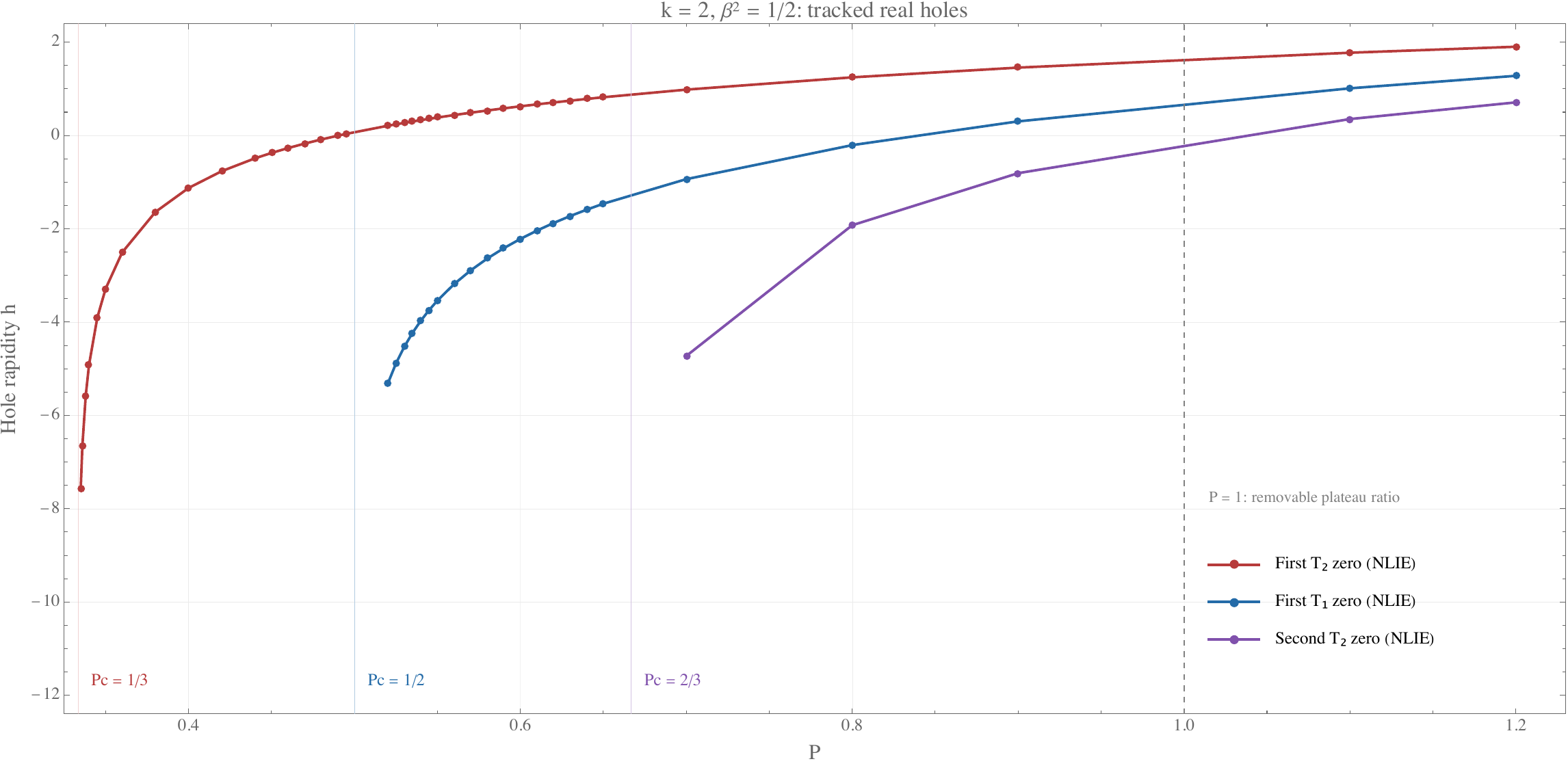}
    \caption{Trajectories of the real holes for $k=2$ at $\beta^2=1/2$. Shown as functions of $P$ are the rapidities of the first $T_2$ zero (red), the first $T_1$ zero (blue), and the second $T_2$ zero (purple), obtained from the NLIEs.
 The colored vertical lines mark the corresponding critical values $P_c=1/3,\ 1/2,\ 2/3$, while the dashed line at $P=1$ indicates the removable plateau-ratio singularity.}
    \label{fig:hole_trajectories}
\end{figure}

Let us now consider an explicit example for $k=2$, for which $Y_1=T_2$. Along the real-$P$ branch, 
\begin{equation}
    \widehat{b}_2^+=\overline{b_2^-},\qquad \widehat{B}^+=\overline{B^-}
\end{equation}
for real $\theta$. The left plateau values \eqref{eq:ac-plateaux} reduce to
\begin{equation}
Y_1^L=\frac{\sin 3p}{\sin p} ,\qquad
\exp\left(B^{\mathrm{L}}\right)=1+b_2^L=\frac{\sin 3p}{\sin p} \mathrm{e}^{-2\mathrm{i} p}.
\end{equation}
They first vanish at
\begin{equation}
    p_c=\frac{\pi}{3}, \qquad P_c=\frac{1}{3\beta\sqrt{k}}.
\end{equation}
For $\pi/3<p<\pi/2$, the analytically continued plateau satisfies $Y_1^L<0$. By contrast, the source-free equation would give
\begin{equation}
Y_1(\theta)=\exp\left[2\operatorname{Re}\left(K^{[+\delta]}\star B^-(\theta)\right)\right]>0.
\end{equation}
An explicit source is therefore required. The first continued sector contains one simple real $T_2$ hole,
\begin{equation}
    T_2(h_{2,1})=Y_1(h_{2,1})=0, \qquad \theta^*_{2,1}=h_{2,1}-\frac{\ri\pi}{2},
\end{equation}
and no further singularities requiring contour corrections. The integral equations become
\begin{equation}\label{eq:ac-k2-one-hole}
\begin{aligned}
\log Y_1={}&\log S_K(\theta-\theta^*_{2,1}-\ri0)
 +K^{[+\delta]}\star B^-
 +K^{[-\delta]}\star\widehat B^+,\\
\log b_2^-={}&d_b^--\ri\pi\nu
 +\log S_G(\theta-\theta^*_{2,1}-\ri\delta)
 +K^{[-\delta]}\star L_1+G\star B^- -\mc F^{-1}\!\left[
 \re^{-(\pi-2\delta)q}\widehat G(q)
 \right]\star\widehat B^+,\\
\log\widehat b_2^+={}&d_{\widehat b}^++\ri\pi\nu
 -\log S_G(\theta-\theta^*_{2,1}-\ri\pi+\ri\delta)
 +K^{[+\delta]}\star L_1+G\star\widehat B^+ -\mc F^{-1}\!\left[
 \re^{(\pi-2\delta)q}\widehat G(q)
 \right]\star B^-.
\end{aligned}
\end{equation}
The $S_K$ source contributes a phase $-\pi$ to $\log Y_1$ for $\theta<h_{2,1}$, producing the required negative left plateau. The hole position $h_{2,1}$ is fixed by
\begin{equation}
1+b_2(\theta^*_{2,1})=0,
\qquad
\log b_2^-(\theta^*_{2,1}+\ri\delta)=-\ri\pi,
\end{equation}
corresponding to $I_{2,1}=-1/2$. Equivalently, the quantization condition may be written as
\begin{equation}
    \mc Z(h_{2,1})+\pi=0,
\end{equation}
where
\begin{equation}
\begin{aligned}
    \mc Z(h_{2,1})&=\operatorname{Im}\log b_2\left(h_{2,1}-\frac{\ri\pi}{2}\right)\\
&=m_{\mathrm{eff}} \re^{h_{2,1}}-\pi \nu+\operatorname{Im} \log S_G(0)\\
&+2 \operatorname{Im} \int_{\mathbb R}
G\left(h_{2,1}-\theta-\frac{\ri\pi}{2}+\ri\delta\right)B^-(\theta)\rd \theta+\frac{1}{2 \pi} \mathrm{PV} \int_{\mathbb{R}} \frac{L_1(\theta)}{\sinh (h_{2,1}-\theta)} \rd \theta.
\end{aligned}
\end{equation}
These one-hole equations remain valid until another zero crosses a contour. The next sectors are characterized by the successive appearance of a $T_1$-hole and a second $T_2$-hole.
We summarize the two subsequent continuation sectors in Table \ref{tab:hole-structure}.
\begin{table}[t]
    \centering
    \renewcommand{\arraystretch}{1.8} 
    \begin{tabular}{c|c|c}
        sector & hole content & quantum numbers \\ \hline
        $\displaystyle \frac{\pi}{3}<p<\frac{\pi}{2}$
        & $h_{2,1}$
        & $\displaystyle I_{2,1}=-\frac12$ \\
        $\displaystyle \frac{\pi}{2}<p<\frac{2\pi}{3}$
        & $h_{2,1},\ h_{1,1}$
        & $\displaystyle I_{2,1}=-\frac12,\quad I_{1,1}=-\frac12$ \\
        $\displaystyle \frac{2\pi}{3}<p<\frac{4\pi}{3}$
        & $h_{2,1},\ h_{1,1},\ h_{2,2}$
        & $\displaystyle I_{2,1}=-\frac12,\quad I_{1,1}=-\frac12,\quad I_{2,2}=-\frac32$
    \end{tabular}
    \caption{Hole content and quantum numbers in the first three analytically continued sectors for $k=2$. The logarithmic branches are fixed by continuous continuation from the source-free sector.}
    \label{tab:hole-structure}
\end{table}
The general quantization conditions are
\begin{equation}\label{eq:ac-k2-sector-quantization}
\begin{aligned}
\log b_2^-\left(
h_{2,a}-\frac{\mathrm{i}\pi}{2}+\mathrm{i}\delta
\right)
&=2\pi\mathrm{i}\,I_{2,a},
\\
\log Y_1\left(
h_{1,a}-\frac{\mathrm{i}\pi}{2}
\right)
&=2\pi\mathrm{i}\,I_{1,a}.
\end{aligned}
\end{equation}
We show the numerical comparison in each continued sector for $k=2$ in Table \ref{tab:k2-sector-comparison}. 
\begin{table}[t]
\centering
\setlength{\tabcolsep}{6pt}
\renewcommand{\arraystretch}{1.08}
\sisetup{
  detect-all,
  group-digits=false
}
\begin{tabular}{cccccc}
\toprule
Sector & $P$ & Hole positions & $n$
& {$J_{2n-1}^{\mathrm{WKB}}$}
& {$J_{2n-1}^{\mathrm{NLIE}}$}
\\
\midrule

\multirow{3}{*}{$1$}
& \multirow{3}{*}{\num{0.360}}
&& 1 &  -0.843203468223501 &  -0.843203468223973 \\
&&$h_{2,1}=-2.50623061$&
  2 &   1.015216975741093 &   1.01521697574122  \\
&&&
  3 & -11.90931709704797  & -11.90931709704913  \\
\addlinespace

\multirow{3}{*}{$2$}
& \multirow{3}{*}{\num{0.600}}
& $h_{2,1}=0.62482922$
& 1 &  -3.738495257771855 &  -3.738495257804455 \\
&& $h_{1,1}=-2.21754089$
& 2 &  -4.112344783549035 &  -4.112344783663933 \\
&&&
  3 & -14.36801863062248  & -14.36801863095273  \\
\addlinespace

\multirow{3}{*}{$3$}
& \multirow{3}{*}{\num{0.800}}
& $h_{2,1}=1.24613547$
& 1 &   -7.257079029792425 &   -7.257079029793214 \\
&& $h_{1,1}=-0.20702046$
& 2 &  -28.30260821619043  &  -28.30260821619582  \\
&& $h_{2,2}=-1.92389852$
& 3 & -198.5773584754558   & -198.577358475521    \\

\bottomrule
\end{tabular}
\caption{Comparison of the asymptotic expansion
\eqref{eq:ac-asymptotic-coefficients} with the WKB coefficients
\eqref{eq:wkb-expansion-coef} in the first three
analytically continued sectors for $k=2$ and $\beta^2=1/2$. The quantities $h_{2,a}$ and $h_{1,a}$ denote the positions of the $T_2$- and $T_1$-holes, respectively.}
\label{tab:k2-sector-comparison}
\end{table}
As $P$ approaches a critical value from within a continued sector, the newly created hole emerges from $\theta=-\infty$ and subsequently moves toward finite rapidity. In Figure \ref{fig:hole_trajectories}, we plot the movement of the $T_1$- and $T_2$-holes according to momentum $P$ for $k=2$ and $\beta^2=1/2$.
The analytic continuation for general $k$ proceeds in the same manner. Immediately above the first critical threshold, the continued solution contains a single $T_k$-hole $h_{k,1}$, whose position is determined together with the auxiliary functions by the corresponding quantization conditions. Table \ref{tab:first-sector-comparison} compares the resulting asymptotic expansions of $\log T_k$ with their WKB coefficients for $k=1,\dots, 6$ at $\beta^2=1/2$. The agreement confirms both the residue correction to the large-$\theta$ expansion and the identification of its coefficients with the local integrals of motion beyond the source-free sector.
\begin{table}[t]
\centering
\setlength{\tabcolsep}{6pt}
\renewcommand{\arraystretch}{1.08}
\sisetup{
  detect-all,
  group-digits=false
}
\begin{tabular}{cccccc}
\toprule
$k$ & $P$ & $h_{k,1}(P)$ & $n$
& {$J_{2n-1}^{\mathrm{WKB}}$}
& {$J_{2n-1}^{\mathrm{NLIE}}$}
\\
\midrule

\multirow{3}{*}{$1$}
& \multirow{3}{*}{\num{0.800}}
& \multirow{3}{*}{\num{-1.33658386}}
& 1 & -0.946666666666667 & -0.946666666666664 \\
&&& 2 &  0.303288888888889 &  0.303288888888887 \\
&&& 3 & -1.4815589587302   & -1.4815589587301   \\
\addlinespace

\multirow{3}{*}{$2$}
& \multirow{3}{*}{\num{0.360}}
& \multirow{3}{*}{\num{-2.50623061}}
& 1 &  -0.8432034682235  &  -0.84320346822201 \\
&&& 2 &   1.0152169757411  &   1.0152169757411  \\
&&& 3 & -11.909317097048   & -11.909317097046   \\
\addlinespace

\multirow{3}{*}{$3$}
& \multirow{3}{*}{\num{0.220}}
& \multirow{3}{*}{\num{-3.78769703}}
& 1 &  -0.7232           &  -0.72319999999862 \\
&&& 2 &   2.1964459435036  &   2.1964459435014  \\
&&& 3 & -65.645450187948   & -65.645450187897   \\
\addlinespace

\multirow{3}{*}{$4$}
& \multirow{3}{*}{\num{0.155}}
& \multirow{3}{*}{\num{-4.45310642}}
& 1 &  -0.48129199452996 &  -0.48129199453032 \\
&&& 2 &  -0.61365998506002 &  -0.61365998507267 \\
&&& 3 & 319.43808762023     & 319.43808762053     \\
\addlinespace

\multirow{3}{*}{$5$}
& \multirow{3}{*}{\num{0.112}}
& \multirow{3}{*}{\num{-7.66946599}}
& 1 &      0.74313142857143 &      0.74313142856761 \\
&&& 2 &    -92.658373080687   &    -92.658373080666   \\
&&& 3 &  38626.433311151       &  38626.43331113        \\
\addlinespace

\multirow{3}{*}{$6$}
& \multirow{3}{*}{\num{0.087}}
& \multirow{3}{*}{\num{-10.08726655}}
& 1 &       3.2206351247541 &       3.2206351247355 \\
&&& 2 &    -973.88152289838   &    -973.88152289607   \\
&&& 3 & 1308110.0026128        & 1308110.0026104        \\

\bottomrule
\end{tabular}
\caption{Comparison of the asymptotic expansion
\eqref{eq:ac-asymptotic-coefficients} with the WKB expansion
\eqref{eq:wkb-expansion-coef} in the first analytically continued
sector for $k=1,\ldots,6$ at $\beta^2=1/2$.
The corresponding $T_k$-hole position is denoted by $h_{k,1}$.}
\label{tab:first-sector-comparison}
\end{table}

Taken together, the source-free and analytically continued solutions show that the same coefficients are encoded in three equivalent ways: as eigenvalues of local integrals of motion in the coset CFT, as coefficients of quantum WKB periods, and as large-rapidity expansions of the function $T_k$. Analytic continuation changes the source content of the NLIEs but preserves this identification.

\section{Conclusion and Outlook}
\label{sec:conclusion}

In this paper, we investigate the quantum integrable structure of the $SU(2)_k\times SU(2)_l/SU(2)_{k+l}$ coset CFT through the ODE/IM correspondence. We compute the first few eigenvalues of the local integrals of motion directly from the free-field realization of the underlying chiral algebra. Although the construction is feasible at low spin, it becomes increasingly cumbersome for higher-spin charges. We therefore develop two complementary approaches: the WKB method and the functional relations, based on the ODE/IM correspondence, which reproduce the lower-spin results and allow the $T$-functions to be reconstructed. In the WKB method, the coefficients in the asymptotic expansion of quantum periods associated with suitable contours on the WKB cycle yield the eigenvalues of the local integrals of motion. From the functional relation approach, we derive the relations among the $T$-functions and formulate the corresponding non-linear integral equations governing these functions, whose asymptotic expansions encode the same local integrals of motion. We further analyze the relation between the quantum WKB period $\Pi_{\mc C}$ and the function $T_k$ and formulate a proposal for its Borel resummation based on the relevant Borel singularities. These results provide a unified and systematic framework for computing the local integrals of motion of the coset CFT directly from an ODE. They extend the range of applicability of the ODE/IM correspondence and make explicit the interplay among quantum integrability, the WKB method, functional relations, and integral equations.

Several questions remain open. First, the relation between the Borel-resummed quantum periods and the exact $T$-functions should be formulated more precisely. The proposal presented here is motivated by the relevant Borel singularities, but this information alone is insufficient to determine the full resurgent structure. A complete treatment would require establishing the appropriate Borel resummation prescriptions and determining the associated Stokes automorphisms. These structures should ultimately be derived from the exact WKB analysis and the global Stokes geometry of the differential equation in the spirit of \cite{Dillinger:1993Voros, Delabaere:1997srq, Delabaere:1999Resurgent}. Second, the analytic continuation procedure developed here should be extended to more general excited states. Such an extension requires a systematic classification of the zeros and poles that cross the integration contours, together with the resulting source terms and quantization conditions. Third, we have focused on the relation between the local integrals of motion for the highest-weight state and the function $T_k$. It would be interesting to determine whether analogous relations exist for the other functions $T_s$.

The present construction describes the conformal limit of the fractional supersymmetric sine-Gordon model \cite{Ahn:1990gn}. It is therefore natural to ask whether the ODE/IM framework developed here can be extended to the full massive theory. Candidate massive NLIEs were proposed in \cite{Dunning:2002tt}, while \cite{Dorey:2006an} provides indications of a corresponding ODE formulation. Another natural direction is to study the nonlocal integrals of motion, which are expected to be encoded in the opposite asymptotic regime of the spectral parameter. This would provide a more complete characterization of the integrable structure of the coset CFT. It would also be worthwhile to generalize the present construction to higher-rank coset models associated with higher-order ordinary differential equations.

The methods developed here have applications beyond two-dimensional integrable field theories. Exact WKB analysis, quantum periods, and TBA-type integral equations also arise in the quantization of Seiberg-Witten curves for four-dimensional $\mc N=2$
theories. It is interesting to investigate the implications of the present construction in these quantum curves, including those associated with Argyres-Douglas theories and more general four-dimensional SCFTs. Such a connection could help clarify how BPS spectra, Stokes phenomena, and quantum periods are organized within a broader ODE/IM framework and provide new insight into 4d SCFTs.

 \subsection*{Acknowledgements}
We would like to thank Hao Ouyang for useful discussions. 
H.S. is supported by the National Natural Science Foundation of China (Grant No. 12405087), Henan Postdoc Foundation (Grant No. 22120055) and the Startup Funding of Zhengzhou University (Grant Nos. 121-35220049, 121-35220581). J.Y. is supported by the National Natural Science Foundation of China (Grant No. 12247103).

\bibliographystyle{JHEP}

\end{document}